\documentclass[a4paper,USenglish,cleveref,autoref,thm-restate,numberwithinsect]{lipics-v2021}

\hideLIPIcs 
\nolinenumbers 
\newcommand{\nl}{}

\pdfoutput=1
\usepackage{mathtools}
\usepackage{booktabs}
\usepackage{dsfont}
\usepackage{algorithm}
\usepackage[noend]{algpseudocode}

\makeatletter
\def\ALG@doentity{
   \edef\ALG@thisblock{\csname ALG@currentblock@\theALG@nested\endcsname}
   \expandafter\ifx\csname ALG@b@\ALG@L @\ALG@thisentity @\ALG@thisblock\endcsname\relax
      \def\ALG@thisblock{0}
   \fi
   \ALG@getentitytext
   \ifnum\ALG@thisblock=0\else\ALG@doend\fi
   \ifx\ALG@text\ALG@x@notext
      \expandafter\ifnum0=\csname ALG@b@\ALG@L @\ALG@thisentity @\ALG@thisblock\endcsname\else
         \item[]\nointerlineskip\noindent\hskip\ALG@tlm\ALG@dobegin
      \fi
   \else
      \item\noindent\hskip\ALG@tlm
      \expandafter\ifnum0=\csname ALG@b@\ALG@L @\ALG@thisentity @\ALG@thisblock\endcsname\else
         \ALG@dobegin
      \fi
   \fi
   \def\ALG@entitiecommand{\ALG@displayentity}
}
\makeatother

\Crefname{algorithm}{Algorithm}{Algorithms}

\renewcommand{\Pr}[1]{\ensuremath{\mathbb{P}\left[#1\right]}}
\newcommand{\Pru}[2]{\ensuremath{\mathbb{P}_{#1}\left[#2\right]}}
\newcommand{\E}{\mathbb{E}}
\newcommand{\Ex}[1]{\ensuremath{\E\left[#1\right]}}
\newcommand{\Exu}[2]{\ensuremath{\E_{#1}\left[#2\right]}}
\newcommand{\ind}[1]{\ensuremath{\mathds{1}\!\left\{#1\right\}}}
\newcommand{\opt}{\ensuremath{\mathrm{OPT}}}
\newcommand{\norm}[1]{\ensuremath{\left\| #1 \right\|_2}}
\newcommand{\vor}{\ensuremath{\mathcal{VOR}}}
\newcommand{\Lf}{\ensuremath{L_{\mathrm{far}}}}
\newcommand{\Ln}{\ensuremath{L_{\mathrm{near}}}}
\newcommand{\eps}{\varepsilon}
\renewcommand{\epsilon}{\varepsilon}

\DeclareMathOperator*{\argmin}{argmin}
\DeclareMathOperator*{\poly}{poly}
\DeclareMathOperator{\polylog}{polylog}
\DeclareMathOperator{\dist}{dist}
\DeclareMathOperator{\cost}{cost}

\allowdisplaybreaks

\title{A Linear-Time Approximation Scheme for Probabilistic \texorpdfstring{$k$}{k}-Center in High Dimensions}
\titlerunning{A Linear-Time Approximation Scheme for Probabilistic $k$-Center in High Dimensions}

\author{Jochem Gelten}
       {Eindhoven University of Technology, The Netherlands}
       {}
       {}
       {}

\author{Morteza Monemizadeh}
       {Eindhoven University of Technology, The Netherlands}
       {}
       {}
       {}

\author{Noela Müller}
       {Eindhoven University of Technology, The Netherlands}
       {}
       {}
       {}

\author{Alexander Munteanu}
       {TU Dortmund University, Germany}
       {}
       {}
       {}

\authorrunning{J. Gelten, M. Monemizadeh, N. Müller, and A. Munteanu}
\Copyright{The authors}

\ccsdesc[500]{Theory of computation~Computational geometry}
\ccsdesc[500]{Theory of computation~Facility location and clustering}
\ccsdesc[300]{Theory of computation~Design and analysis of algorithms}

\keywords{probabilistic clustering, k-center, uncertain data, high-dimensional Euclidean space, stochastic subgradient descent, linear-time approximation scheme}

\begin{document}

\maketitle

\begin{abstract}
We study the probabilistic $k$-center problem in $\mathbb{R}^d$, where each of $n$ uncertain points follows an independent discrete probability distribution over at most $z$ candidate locations (plus an inactive state). The goal is to place $k$ centers in $\mathbb{R}^d$ prior to sampling so as to minimize the expected maximum distance from any active sampled point to its nearest center (the unassigned model).

Following foundational $O(1)$-approximations for metric uncertain $k$-center by Guha and Munagala~\cite{GuhaM09} (PODS'09) and subsequent algorithms for the assigned variant in $\mathbb{R}^d$~\cite{DBLP:conf/pods/AlipourJ18,constApprox}, the only prior $(1+\eps)$-approximation for $k > 1$ is due to Huang and Li~\cite{DBLP:conf/soda/HuangL17} (SODA'17). Assuming constant $k$ and $d$, they gave a PTAS running in $n^{O(\eps^{-(2d+2)}dk^5)}$ time in the existential ($z=1$) model and $n^{O_{d,k,\eps}(1)}$ time in the locational model, leaving open whether exponential dimension dependence can be avoided.

We present the first linear-time approximation scheme (LTAS) for probabilistic $k$-center in arbitrary dimension $d$. For any $\eps > 0$ and $\delta \in (0,1)$, our algorithm computes a $(1+\eps)$-approximation with probability at least $1-\delta$ in $2^{\tilde{O}(k^4/\eps^6)}\cdot\tilde{O}(nzd\log(2/\delta))$ time, where $\tilde{O}(\cdot)$ hides factors polylogarithmic in $n, z, d, k$, and $1/\eps$; for fixed $k$ and $\eps$, this is near-linear in the input size $nzd$.
\end{abstract}

\section{Introduction}\label{sec:introduction}

\subparagraph*{Problem Motivation.}
Many geometric clustering and facility location problems arise when input positions are uncertain. Consider placing $k$ base stations to serve $n$ mobile users: service quality is governed by the active user farthest from its nearest station. Users are neither stationary nor deterministically located, visiting a finite set of recurring locations according to an empirical mobility profile and occasionally going offline. Summarizing each user by a static point such as their mean ignores spatial variance, whereas covering every candidate location treats arbitrarily rare positions on par with frequent ones.

A principled way to capture this trade-off is to model each user $i \in [n]$ by a discrete probability distribution $D_i$ over at most $z$ candidate locations in $\mathbb{R}^d$, augmented with a null state $\bot$ indicating that user $i$ is inactive. In the resulting \emph{probabilistic $k$-center} problem, the objective is to choose $k$ centers in $\mathbb{R}^d$ prior to sampling so as to minimize the \emph{expected maximum distance} from any active sampled point to its nearest center. Related stochastic clustering formulations arise in sensor networks with noisy localization, emergency responder staging under uncertain demand, and probabilistic shape fitting~\cite{CormodeM08,GuhaM09,PSEB1,DBLP:conf/soda/HuangL17,PSEB2}.

\subparagraph*{Problem Formulation.}
We study the probabilistic $k$-center problem in $d$-dimensional Euclidean space $\mathbb{R}^d$. Given $n, z, d \in \mathbb{N}$, an instance $\mathcal{D} = (D_1, \dots, D_n)$ consists of $n$ discrete probability distributions over $\mathbb{R}^d \cup \{\bot\}$, where $\bot \notin \mathbb{R}^d$ denotes a \emph{null location} modeling the absence of a point. Each distribution $D_i$ is supported on $\bot$ together with at most $z$ locations in $\mathbb{R}^d$; by padding with zero-probability locations if needed, we assume without loss of generality that every $D_i$ is supported on $q_{i0} = \bot$ and $z$ candidate locations $\{q_{i1}, \dots, q_{iz}\} \subseteq \mathbb{R}^d$. Outcome $q_{ij}$ ($j \in \{0, \dots, z\}$) is drawn with probability $p_{ij} \in [0, 1]$, where $\sum_{j=0}^z p_{ij} = 1$; in particular, point $i$ is absent with probability $p_{i0}$.

We write $\mathbf{R} = (\mathbf{R}_1, \dots, \mathbf{R}_n) \sim \mathcal{D}$ for a sample obtained by drawing $\mathbf{R}_i \sim D_i$ independently for each $i \in [n]$ (from the product distribution $D_1 \otimes \dots \otimes D_n$), and $r = (r_1, \dots, r_n) \in (\mathbb{R}^d \cup \{\bot\})^n$ for a deterministic realization of $\mathbf{R}$. Let $\dist(\cdot, \cdot)$ denote the Euclidean distance on $\mathbb{R}^d$, extended to $\bot$ via $\dist(\bot, c) = \dist(c, \bot) = 0$ for all $c \in \mathbb{R}^d \cup \{\bot\}$ so that absent points incur zero cost. For any tuple of centers $C = (c_1, \dots, c_k) \in (\mathbb{R}^d)^k$, its \emph{expected $k$-center cost} on $\mathcal{D}$ is
\begin{equation}\label{eq:g_function}
    g_{\mathcal{D}}(C) \;:=\; \Exu{\mathbf{R} \sim \mathcal{D}}{\max_{i \in [n]} \min_{\ell \in [k]} \dist(\mathbf{R}_i, c_\ell)}.
\end{equation}
Once the centers $C$ are chosen, a sample $\mathbf{R} \sim \mathcal{D}$ is drawn, each active point $\mathbf{R}_i \neq \bot$ connects to its nearest center in $C$ (the \emph{unassigned} model), and $g_{\mathcal{D}}(C)$ evaluates the expected maximum connection distance across $i \in [n]$.

\begin{definition}[Probabilistic $k$-Center Clustering]\label{def:k-center}
Given a tuple $\mathcal{D} = (D_1, \dots, D_n)$ of $n$ discrete distributions, each supported on $\bot$ and at most $z$ locations in $\mathbb{R}^d$, and an integer $k \ge 1$, the \emph{probabilistic $k$-center} problem asks for a tuple of centers $C = (c_1, \dots, c_k) \in (\mathbb{R}^d)^k$ minimizing $g_{\mathcal{D}}(C)$.
\end{definition}

Let $C^*(\mathcal{D}) = (c^*_1, \dots, c^*_k) \in \argmin_{C \in (\mathbb{R}^d)^k} g_{\mathcal{D}}(C)$ denote a fixed optimal center tuple (breaking ties arbitrarily) and $\opt(\mathcal{D}, k) := g_{\mathcal{D}}(C^*(\mathcal{D}))$ denote the optimal expected cost. When $\mathcal{D}$ and $k$ are clear from context, we write $g(C)$, $C^*$, and $\opt$.

\subparagraph*{Special Cases and Prior Work.}
Probabilistic $k$-center generalizes both deterministic Euclidean $k$-center clustering and the probabilistic $1$-center problem, combining the algorithmic challenges of both (see \Cref{tab:prior-work}).

\begin{itemize}
\item \textbf{Deterministic Euclidean $k$-Center ($z=1$, $p_{i1}=1$).}
When each distribution $D_i$ places probability $1$ on a single point in $\mathbb{R}^d$, \Cref{def:k-center} reduces to covering $n$ points by $k$ congruent balls of minimum radius. Exact Euclidean $k$-center is $\mathsf{NP}$-hard already for $k=2$ when the dimension $d$ is part of the input~\cite{NP-hard-k}, and remains $\mathsf{NP}$-hard in the plane ($d=2$) when $k$ is part of the input~\cite{NP-hard-d,MegiddoS84}. Gonzalez's farthest-first traversal~\cite{Gonzalez1985} gives a polynomial-time $2$-approximation in $O(nkd)$ time. For fixed $k$ and $\eps$, B\u{a}doiu, Har-Peled, and Indyk~\cite{coresets-k-center} bypassed exponential dimension dependence via coresets of size $O(1/\eps^2)$ for the smallest enclosing ball, achieving a $(1+\eps)$-approximation in $2^{O(k\log k/\eps^2)} dn$ time; B\u{a}doiu and Clarkson~\cite{smaller-coresets} tightened the coreset size to $\lceil 2/\eps \rceil$, improving the running time to $2^{O(k\log k/\eps)} dn$.

\item \textbf{Probabilistic $1$-Center / Smallest Enclosing Ball ($k=1$).}
For $k=1$, \Cref{def:k-center} is the \emph{probabilistic smallest enclosing ball (PSEB)} problem. Munteanu, Sohler, and Feldman~\cite{PSEB1} (SoCG'14) gave a $(1+\eps)$-approximation in $O(\frac{dnz}{\eps^3}\log\frac{1}{\eps} + \frac{1}{\eps^{O(d)}})$ time up to polylogarithmic terms (as quoted in~\cite{PSEB2}), linear in $n$ but exponential in $d$. Krivo\v{s}ija and Munteanu~\cite{PSEB2} (SoCG'19) removed the exponential dependence on $d$ via projected stochastic subgradient descent on the convex objective $c \mapsto \Exu{\mathbf{R} \sim \mathcal{D}}{\max_{i \in [n]} \dist(\mathbf{R}_i, c)}$ in $\tilde{O}(nzd\eps^{-3} + nd\eps^{-4})$ time.

\item \textbf{Probabilistic $k$-Center for General $k$.}
Cormode and McGregor~\cite{CormodeM08} initiated the study of uncertain clustering, and Guha and Munagala~\cite{GuhaM09} gave the first polynomial-time $O(1)$-approximations for metric probabilistic $k$-center in both the unassigned model (\Cref{def:k-center}) and the \emph{assigned} model (where each $D_i$ is pre-assigned to a fixed center). For unassigned Euclidean probabilistic $k$-center, Huang and Li~\cite{DBLP:conf/soda/HuangL17} gave a PTAS for constant $k$ and $d$, running in $n^{O(\eps^{-(2d+2)}dk^5)}$ time for $z=1$ and $n^{O_{d,k,\eps}(1)}$ time for $z \ge 1$. For the assigned model in $\mathbb{R}^d$, Alipour and Jafari~\cite{DBLP:conf/pods/AlipourJ18} obtained a $(3+\eps)$-approximation via deterministic $k$-center on $n$ proxy points, and Alipour~\cite{constApprox} gave a $4$-approximation under expected distances using $O(nzk^2)$ distance evaluations.
\end{itemize}

\begin{table}[t]
\centering
\caption{Approximation algorithms for probabilistic $k$-center on $n$ distributions in $\mathbb{R}^d$ over $\le z$ non-null locations. All rows study the unassigned model (\Cref{def:k-center}) except~\cite{DBLP:conf/pods/AlipourJ18,constApprox} (assigned, with expected distances in~\cite{constApprox};~\cite{GuhaM09} covers both); $\tilde{O}(\cdot)$ hides $\polylog(n,z,d,k,1/\eps)$ factors.}
\label{tab:prior-work}
\scriptsize\setlength{\tabcolsep}{1.5pt}
\begin{tabular*}{\textwidth}{@{\extracolsep{\fill}}llcc@{}}
\toprule
\nl\textbf{Reference} & \textbf{Setting} & \textbf{Approx.} & \textbf{Running Time} \\
\midrule
\nl Munteanu et al.~\cite{PSEB1} & $k = 1$ & $1+\eps$ & $\tilde{O}\bigl(\frac{dnz}{\eps^3}\log\frac{1}{\eps} + \frac{1}{\eps^{O(d)}}\bigr)$ \\
\nl Krivo\v{s}ija, Munteanu~\cite{PSEB2} & $k = 1$ & $1+\eps$ & $\tilde{O}(nzd\eps^{-3} + nd\eps^{-4})$ \\
\midrule
\nl Guha, Munagala~\cite{GuhaM09} & General $k$, metric & $O(1)$ & $\poly(n, z, d)$ \\
\nl Huang, Li~\cite{DBLP:conf/soda/HuangL17} & Const.\ $k, d$ & $1+\eps$ & $n^{O(\eps^{-(2d+2)}dk^5)}$ ($z=1$); PTAS \\
\nl Alipour, Jafari~\cite{DBLP:conf/pods/AlipourJ18} & General $k$ (assigned) & $3+\eps$ & Det.\ $k$-center on $n$ pts \\
\nl Alipour~\cite{constApprox} & General $k$ (assigned) & $4$ & $O(nzk^2)$ dist.\ evals. \\
\nl\textbf{This work (\Cref{thm:main1pluseps})} & \textbf{General $k$, high $d$} & $\mathbf{1+\eps}$ & $\mathbf{2^{\tilde{O}(k^4/\eps^6)} \cdot \tilde{O}(nzd\log(2/\delta))}$ \\
\bottomrule
\end{tabular*}
\end{table}

These prior results leave open a natural question: \emph{Does unassigned probabilistic $k$-center in $\mathbb{R}^d$ admit a $(1+\eps)$-approximation in $2^{(k/\eps)^{O(1)}} \cdot \tilde{O}(nzd)$ time, scaling near-linearly in $n$, $z$, and $d$ for fixed $k$ and $\eps$?}

\subsection{Our Contributions}\label{sec:contributions}

Throughout, $\tilde{O}(\cdot)$ hides factors polylogarithmic in $n, z, d, k$, and $1/\eps$; following~\cite{KumarSS10}, we refer to an approximation scheme running in $f(k,\eps)\cdot\tilde{O}(nzd)$ time (near-linear in input size, including $O(\log(nz))$ sorting factors) as a \emph{linear-time approximation scheme (LTAS)}. We answer the question above affirmatively.

\begin{theorem}\label{thm:main1pluseps}
For any $\eps > 0$ and failure probability $\delta \in (0, 1)$, there exists a randomized algorithm for the probabilistic $k$-center problem in $\mathbb{R}^d$ that, with probability at least $1 - \delta$, returns a tuple of $k$ centers $\widetilde{C} \in (\mathbb{R}^d)^k$ satisfying $g_{\mathcal{D}}(\widetilde{C}) \le (1+\eps)\opt(\mathcal{D}, k)$ in time
$    2^{\tilde{O}(k^4/\eps^6)} \cdot \tilde{O}\bigl(nzd \cdot \log(2/\delta)\bigr).$ 
\end{theorem}

\Cref{thm:main1pluseps} yields the first $(1+\eps)$-approximation for unassigned probabilistic $k$-center in arbitrary dimension $d$, improving upon polynomial-time $O(1)$-approximations~\cite{GuhaM09} and replacing the constant-$k$, constant-$d$ superlinear $n^{O_{d,k,\eps}(1)}$ bound of Huang and Li~\cite{DBLP:conf/soda/HuangL17} with near-linear $\tilde{O}(nzd)$ dependence, which is optimal up to polylogarithmic factors since specifying $n$ distributions over $z$ locations in $\mathbb{R}^d$ takes $\Theta(nzd)$ coordinates.

\subsection{Technical Overview}\label{sec:tech-overview}

Designing a $(1+\eps)$-approximation in high dimensions requires overcoming four geometric and probabilistic obstacles. We outline these challenges and the main ideas of our approach below.

\subparagraph*{1. Global vs.\ Cluster-Wise Sparsity.}
As observed by Munteanu, Sohler, and Feldman~\cite{PSEB1} for $k=1$, the behavior of samples $\mathbf{R} \sim \mathcal{D}$ depends sharply on the total non-null probability mass $\sum_{i=1}^n \sum_{j=1}^z p_{ij}$. If this total mass is at most a small threshold $\eps_0 = \Theta(\eps)$, then a sample $\mathbf{R} \sim \mathcal{D}$ almost always contains at most one active point. Conditioning on single-point samples shows that the maximum distance in~\eqref{eq:g_function} agrees within a factor of $(1 - \eps_0)$ with the sum of distances (\Cref{lem:sparse-reduction}), reducing probabilistic $k$-center directly to static weighted Euclidean $k$-median on the candidate locations, which can be $(1+\eps_0/4)$-approximated via high-dimensional $k$-median coresets~\cite{KumarSS10,FeldmanL11,CohenAddadSS21}.

When the total non-null mass exceeds $\eps_0$, however, samples typically contain multiple active points and the global $k$-median relaxation fails. Worse still, for $k > 1$, global density does not imply cluster-wise density: if we partition $\mathbb{R}^d$ into the Voronoi cells of an optimal $k$-center tuple $C^* = (c^*_1, \dots, c^*_k)$, some optimal cells may be \emph{dense} (hit by a sample $\mathbf{R} \sim \mathcal{D}$ with probability at least $\eps_0^2/k$), whereas the remaining cells are \emph{sparse} (each hit with probability below $\eps_0^2/k$). Iterative sampling rarely observes sparse clusters, while $k$-median reductions fail on dense ones. Our algorithm bridges these two regimes: we guess the subset of dense cluster indices ($2^k$ choices), approximate the dense centers via stochastic first-order updates, and place the remaining centers via a distance-pruned weighted median reduction.

\subparagraph*{2. Non-Convexity and Oracle-Routed Updates.}
For $k=1$, Krivo\v{s}ija and Munteanu~\cite{PSEB2} exploited the convexity of $c \mapsto \max_{i \in [n]} \dist(r_i, c)$ on each realization $r$ by stepping toward the farthest active point of $r$ via projected stochastic subgradient descent (SGD). They also proved that any data structure answering high-dimensional farthest-point queries within factor below $\sqrt{2}$ needs $\Omega(\min\{n, \exp(d^{1/3})\})$ bits, and noted that combining B\u{a}doiu--Clarkson coresets~\cite{smaller-coresets} with approximate furthest-neighbor search~\cite{GoelIV01} yields only a $\sqrt{2}(1+\eps)$-approximation due to the $\sqrt{2}$ furthest-neighbor factor. Working directly on samples avoids this barrier, yet for $k > 1$ the objective $\max_i \min_\ell \dist(r_i, c_\ell)$ is non-convex: moving the currently closest center toward the farthest active point can trap centers in suboptimal configurations.

Our key observation (\Cref{lem:update_function}) is that convexity is unnecessary if updates are routed through the \emph{optimal Voronoi partition}. Given a realization $r$, let $r_j$ be the active point from the dense optimal clusters whose distance to our current dense-center tuple is largest, and let $\ell^*$ be the index of the optimal Voronoi cell containing $r_j$. Stepping \emph{only} the $\ell^*$-th current center toward $r_j$ yields a pseudo-subgradient inner-product bound toward the optimal dense-center tuple (because the $\ell^*$-th current center's distance to $r_j$ is at least $r_j$'s distance to our current center set, while $c^*_{\ell^*}$ lies within the optimal dense-cluster radius of $r_j$), so up to the $O(\eta^2)$ step-size term, squared distance to the optimal dense centers decreases on average across iterations proportionally to the cost gap.

\subparagraph*{3. Overcoming Sparse-Cluster Masking via Top-$M$ Inspection.}
Executing this update on a sample requires identifying the active dense-cluster point $r_j$ farthest from our current dense centers, together with its optimal cell index $\ell^*$. Crucially, the overall farthest point in a sample need not come from a dense cluster: a rare draw from a sparse optimal cluster can lie much farther away and mask all dense-cluster points, while guessing $r_j$ among all $n$ coordinates would introduce an $n$-way branch per step.

To avoid depending on $n$, we show (\Cref{lem:bound-L2}) that the expected number of sparse-cluster points in a sample $\mathbf{R} \sim \mathcal{D}$ is at most $2\eps_0^2$. By independence across the $n$ points, the probability that at least $M$ sparse-cluster points appear simultaneously in a single sample is at most $(2\eps_0^2)^M / M!$. Hence, if we inspect only the $M$ active points of the sample farthest from our current dense centers for $M = O\bigl(1 + \frac{\log k}{\log(1/\eps)}\bigr)$, then with probability $1 - O(\eps_0^3 / k^2)$ the farthest dense-cluster point is among them (or no dense-cluster point is realized at all, in which case skipping the step is exact). Branching over these $M$ candidates and their optimal dense-cluster indices across $T = O(k^4/\eps_0^6)$ steps explores $2^{\tilde{O}(k^4/\eps_0^6)}$ trajectories, independent of $n$, $z$, and $d$. To initialize within distance $O(k^2 \opt / \eps_0^2)$ of the optimal dense centers and calibrate the step size, we extract $2$-approximate centers using Gonzalez's farthest-first traversal~\cite{Gonzalez1985} on $\tilde{O}(k/\eps_0^2)$ initial samples (\Cref{lem:initialization-1+eps}).

\subparagraph*{4. Completing Sparse Clusters via Distance Pruning.}
Once we have a near-optimal center tuple for the dense clusters, we must place the remaining $k'$ centers for the sparse clusters without knowing which candidate locations belong to which optimal Voronoi cells. We order all $nz$ candidate locations by their distance to the chosen dense centers and collect the farthest locations up to total probability mass $\eps_0$, leaving the closer locations to be served by the dense centers. Because this far-away group has total probability mass at most $\eps_0$, placing $k'$ new centers while keeping the already-chosen dense centers open reduces to a fixed-center weighted Euclidean median problem, which we solve via strong unconstrained $k$-median coresets~\cite{FeldmanL11,CohenAddadSS21} and convex $1$-median optimization (\Cref{lem:fixed-median}).

A subtle issue is \emph{misclassification}: candidate locations belonging to sparse optimal clusters may lie closer to our dense centers than the distance cutoff $\Delta$, and thus be excluded from the far-away group and receive no new center. Serving these misclassified sparse locations via the dense centers adds at most $\eps_0^2 \Delta$ to the expected cost, since each lies within distance $\Delta$ and sparse optimal clusters altogether are hit with probability at most $\eps_0^2$. At the same time, by choice of the cutoff $\Delta$, candidate locations at distance at least $\Delta$ from our dense centers carry total probability mass exceeding $\eps_0$, whereas all sparse optimal clusters combined carry mass at most $2\eps_0^2 \ll \eps_0$. Consequently, at least $\eps_0/2$ of the probability mass beyond distance $\Delta$ must belong to dense optimal clusters, forcing our dense centers to incur expected cost at least $\Omega(\eps_0 \Delta)$ on dense clusters alone. The misclassification error $\eps_0^2 \Delta$ is therefore absorbed into $O(\eps_0)$ times the dense-cluster cost (\Cref{lem:finding partition}).

\section{Preliminaries and Basic Properties}\label{sec:preliminaries}

\subparagraph*{Euclidean Product Spaces and Projections.}

For \(m \in \mathbb{N}\), let \([m] := \{1, \dots, m\}\) denote the set of the first \(m\) positive integers. Throughout, we use the standard Euclidean geometry on \(\mathbb{R}^d\). In particular, for \(x \in \mathbb{R}^d\), let \(\norm{x} = \sqrt{\sum_{j=1}^d x_j^2}\) denote the Euclidean norm, which measures the usual distance of \(x\) from the origin. 
We will also work with tuples of vectors indexed by a finite non-empty set \(K\). For any such index set \(K\) and tuples \(C = (c_\ell)_{\ell \in K}, C' = (c'_\ell)_{\ell \in K} \in (\mathbb{R}^d)^K\), we identify \((\mathbb{R}^d)^K\) with \(\mathbb{R}^{d|K|}\) under the inner product \(\langle C, C' \rangle := \sum_{\ell \in K} \langle c_\ell, c'_\ell \rangle\) and norm \(\norm{C} := \sqrt{\sum_{\ell \in K} \norm{c_\ell}^2}\). Thus, the inner product and norm on the space of tuples are obtained by aggregating the corresponding quantities over all indices in \(K\). In particular, the norm measures the overall Euclidean size of the tuple.

We introduce some notation for Euclidean balls and projections onto them. For \(C_0 \in (\mathbb{R}^d)^K\) and \(\rho \ge 0\), let \(B(C_0, \rho) := \{C \in (\mathbb{R}^d)^K : \norm{C - C_0} \le \rho\}\) denote the closed Euclidean ball in \((\mathbb{R}^d)^K\), centered at \(C_0\) with radius \(\rho\). The orthogonal projection onto this ball is denoted by $\Pi_{B(C_0, \rho)} : (\mathbb{R}^d)^K \to B(C_0, \rho)$. It leaves a point unchanged if it already belongs to the ball and otherwise maps it to the closest point on the boundary of the ball. More explicitly, it is given by $\Pi_{B(C_0,\rho)}(\widehat{C}) = \widehat{C}$ if $\norm{\widehat{C} - C_0} \le \rho$ and $C_0 + \rho \frac{\widehat{C} - C_0}{\norm{\widehat{C} - C_0}}$ otherwise.

We also use the following convention for distances involving a special symbol $\bot$. Recall that $\dist(x, c) = \norm{x - c}$ for $x, c \in \mathbb{R}^d$, while $\dist(x, c) = 0$ if $x = \bot$ or $c = \bot$. This convention allows us to handle cases involving $\bot$ without introducing separate expressions.

Finally, for an event $E$, $\ind{E} \in \{0,1\}$ denotes its indicator, which equals $1$ when $E$ occurs and \(0\) otherwise.

\subparagraph*{Location-Restricted Distributions and Clustering Objectives.}
Given $\mathcal{D} = (D_1, \dots, D_n)$, each $D_i$ assigns probability $p_{ij}$ to $q_{ij}$ for $j \in \{0, \dots, z\}$, where $q_{i0} = \bot$, $q_{ij} \in \mathbb{R}^d$ for $j \in [z]$, and $\sum_{j=0}^z p_{ij} = 1$. Let $L := \{q_{ij} : i \in [n],\, j \in [z]\}$ denote the indexed collection of all $nz$ non-null candidate locations (treating $q_{ij}$ and $q_{i'j'}$ for $(i,j) \neq (i',j')$ as distinct indexed items even if their coordinates in $\mathbb{R}^d$ coincide, and identifying a non-null draw $\mathbf{R}_i$ from $D_i$ with the corresponding indexed item $q_{ij} \in L$). For any $S \subseteq L$ and $i \in [n]$, define
\[
    P_i(S) \;:=\; \sum_{j \in [z] : q_{ij} \in S} p_{ij} \qquad\text{and}\qquad P(S) \;:=\; \sum_{i=1}^n P_i(S) \;=\; \sum_{q_{ij} \in S} p_{ij},
\]
so $P(S) = \Exu{\mathbf{R} \sim \mathcal{D}}{\sum_{i=1}^n \ind{\mathbf{R}_i \in S}}$ is the expected number of active points from $S$ in a sample $\mathbf{R} \sim \mathcal{D}$.

For any $S \subseteq L$, define the \emph{location-restricted distribution} $D_{i,S}$ on $\mathbb{R}^d \cup \{\bot\}$ by keeping the probability $p_{ij}$ of each $q_{ij} \in S$ unchanged and redirecting all excluded locations $q_{ij} \in L \setminus S$ to $\bot$ (so $\Pru{\mathbf{X}\sim D_{i,S}}{\mathbf{X} = \bot} = 1 - P_i(S)$). Setting $\mathcal{D}_S := (D_{1,S}, \dots, D_{n,S})$, for any non-empty index set $K$ and center tuple $C = (c_\ell)_{\ell \in K} \in (\mathbb{R}^d)^K$, we define the restricted probabilistic $|K|$-center cost and the weighted $|K|$-median cost on $S$, respectively, by
\begin{align}
    g_{\mathcal{D}_S}(C) &:= \Exu{\mathbf{R} \sim \mathcal{D}_S}{\max_{i \in [n]} \min_{\ell \in K} \dist(\mathbf{R}_i, c_\ell)}\nonumber\\
    &\phantom{:}= \Exu{\mathbf{R} \sim \mathcal{D}}{\max_{i \in [n]} \min_{\ell \in K} \dist(\mathbf{R}_i, c_\ell) \ind{\mathbf{R}_i \in S}}, \label{eq:restricted-g}\\
    \cost_{\mathrm{med}}(\mathcal{D}_S, C) &:= \Exu{\mathbf{R} \sim \mathcal{D}_S}{\sum_{i=1}^n \min_{\ell \in K} \dist(\mathbf{R}_i, c_\ell)}
    = \sum_{q_{ij} \in S} p_{ij} \min_{\ell \in K} \dist(q_{ij}, c_\ell). \label{eq:restricted-med}
\end{align}
By linearity of expectation, $\cost_{\mathrm{med}}(\mathcal{D}_S, C)$ coincides with the static weighted Euclidean $|K|$-median objective on the point set $S$ with non-negative weights $p_{ij}$.

\subparagraph*{Voronoi Partitions and Optimal Dense/Sparse Decomposition.}
To assign every point of $\mathbb{R}^d$ to a unique nearest center, we break distance ties lexicographically by index.

\begin{definition}[Tie-Broken Voronoi Partition]\label{def:voronoi}
For a tuple of centers $C = (c_1, \dots, c_k) \in (\mathbb{R}^d)^k$, the \emph{Voronoi cell} of $c_\ell$, $\ell \in [k]$, is
\begin{align*}
    \vor(c_\ell) := \bigl\{x \in \mathbb{R}^d \,\big|\, &\dist(x, c_\ell) < \dist(x, c_j) \text{ for all } j < \ell\\
    &\text{and } \dist(x, c_\ell) \le \dist(x, c_j) \text{ for all } j > \ell\bigr\}.
\end{align*}
\end{definition}

The cells $\{\vor(c_\ell)\}_{\ell \in [k]}$ partition $\mathbb{R}^d$. Fix an optimal $k$-center tuple $C^* = (c^*_1, \dots, c^*_k)$ for $\mathcal{D}$, and let $\sigma^* : \mathbb{R}^d \to [k]$ be the optimal assignment map given by $\sigma^*(x) = \ell \iff x \in \vor(c^*_\ell)$. For a realization $r = (r_1, \dots, r_n)$ and $\ell \in [k]$, let $V^*_\ell(r) := \{r_i : i \in [n],\, r_i \in \vor(c^*_\ell)\}$ denote the set of active points of $r$ falling in $\vor(c^*_\ell)$, and let $\pi_\ell := \Pru{\mathbf{R} \sim \mathcal{D}}{V^*_\ell(\mathbf{R}) \neq \emptyset}$ be the probability that a sample hits optimal cluster $\ell$. Given an internal accuracy parameter $\eps_0 \in (0, 1/2)$, we partition $[k]$ into \emph{dense} and \emph{sparse} optimal cluster indices:
\begin{equation}\label{def:kstar}
    D^* \;:=\; \left\{\ell \in [k] : \pi_\ell \ge \frac{\eps_0^2}{k}\right\} \qquad\text{and}\qquad S^* \;:=\; [k] \setminus D^*.
\end{equation}
For any $K \subseteq [k]$, let $L_K := \{q_{ij} \in L : q_{ij} \in \bigcup_{\ell \in K} \vor(c^*_\ell)\}$ and $\mathcal{D}_K := \mathcal{D}_{L_K}$. For a realization $r$ and non-empty $K \subseteq [k]$ with $C = (c_\ell)_{\ell \in K} \in (\mathbb{R}^d)^K$, define the per-realization maximum distance on $L_K$ by
\begin{equation}\label{eq:mK-def}
    m_K(r; C) \;:=\; \max_{i \in [n]} \min_{\ell \in K} \dist(r_i, c_\ell) \cdot \ind{r_i \in L_K},
\end{equation}
writing $m(r; C) := m_{[k]}(r; C)$ when $K = [k]$, and set $g_K(C) := g_{\mathcal{D}_K}(C) = \Exu{\mathbf{R} \sim \mathcal{D}}{m_K(\mathbf{R}; C)}$. For $C^*_K := (c^*_\ell)_{\ell \in K}$, every location $q \in L_K$ has its nearest center from $C^*$ already in $C^*_K$, whence $\min_{\ell \in K} \dist(q, c^*_\ell) = \min_{\ell \in [k]} \dist(q, c^*_\ell)$ and $g_K(C^*_K) = g_{\mathcal{D}_{L_K}}(C^*) \le \opt$.

\subparagraph*{Basic Structural Primitives.}
We conclude this section with three foundational properties of $g_{\mathcal{D}}$, proved in \Cref{app:preliminaries}. First, although $\mathbf{R} \sim \mathcal{D}$ ranges over $(z+1)^n$ outcomes, $X = \max_{i \in [n]} \min_{\ell \in [k]} \dist(\mathbf{R}_i, c_\ell)$ is the maximum of $n$ independent scalar random variables supported on at most $nz + 1$ values; sweeping the sorted distances while maintaining the product CDF $\Pr{X \le x} = \prod_{i=1}^n \Pr{X_i \le x}$ evaluates $g_{\mathcal{D}}(C)$ deterministically in near-linear time.

\begin{restatable}{lemma}{lemcostcomp}\label{lem:cost-computation}
Given any center tuple $C = (c_1, \dots, c_k) \in (\mathbb{R}^d)^k$, the exact expected cost $g_{\mathcal{D}}(C)$ can be computed deterministically in $O(nzkd + nz \log(nz))$ time.
\end{restatable}

Second, extending the $1$-center observation of Munteanu et al.~\cite{PSEB1} to arbitrary $k \ge 1$, when $P(L) \le \eps'$, for each $i \in [n]$ all remaining $n-1$ coordinates of $\mathbf{R} \sim \mathcal{D}$ simultaneously draw $\bot$ with probability at least $1 - \eps'$, sandwiching $g_{\mathcal{D}}(C)$ tightly against $\cost_{\mathrm{med}}(\mathcal{D}, C)$.

\begin{restatable}{lemma}{lemsparsered}\label{lem:sparse-reduction}
Suppose $P(L) \le \eps'$ for some $\eps' \in (0, 1)$. Then for every tuple $C \in (\mathbb{R}^d)^k$,
\[
    (1 - \eps')\,\cost_{\mathrm{med}}(\mathcal{D}, C) \;\le\; g_{\mathcal{D}}(C) \;\le\; \cost_{\mathrm{med}}(\mathcal{D}, C).
\]
\end{restatable}

Third, using $a + b = \max(a,b) + \min(a,b)$ together with coordinate-wise independence on disjoint location subsets $L_1 \cap L_2 = \emptyset$, the sum of restricted expected costs on $L_1$ and $L_2$ exceeds the expected cost on $L_1 \cup L_2$ by at most a $(1 + P(L_2))$ factor.

\begin{restatable}{lemma}{lemmerge}\label{cl:merge_subsets}
For any disjoint subsets $L_1, L_2 \subseteq L$, any non-empty index set $K$, and any tuple $C \in (\mathbb{R}^d)^K$,
\[
    g_{\mathcal{D}_{L_1}}(C) + g_{\mathcal{D}_{L_2}}(C) \;\le\; \bigl(1 + P(L_2)\bigr)\, g_{\mathcal{D}_{L_1 \cup L_2}}(C).
\]
\end{restatable}

\section{Algorithmic Framework and the Global Sparse Regime}\label{sec:framework}

Given a target accuracy parameter $\eps > 0$, we set the internal accuracy parameter throughout our algorithms to
\begin{equation}\label{eq:eps0-def}
    \eps_0 \;:=\; \frac{\min(\eps, 1)}{18} \;\in\; \left(0, \frac{1}{18}\right].
\end{equation}

\subparagraph*{Modular Description of the Algorithm.}
Our algorithm is organized into three procedures (\Cref{alg:complete-sparse,alg:k-SGD-1+eps,alg:pk-center1+eps}):
\begin{enumerate}
\item \textsc{CompleteSparse} (\Cref{alg:complete-sparse}): Given a non-empty subset $K \subseteq [k]$ and partial centers $C_K \in (\mathbb{R}^d)^K$, it returns $C_K$ directly if $|K| = k$. Otherwise, it orders $L$ by non-decreasing distance to $C_K$, extracts the largest tail $\Lf$ of farthest locations satisfying $P(\Lf) \le \eps_0$, and places $k - |K|$ additional centers via fixed-center weighted median on $\Lf$ (\Cref{lem:fixed-median}).
\item \textsc{DenseClustersSGD} (\Cref{alg:k-SGD-1+eps}): Approximates the optimal dense-cluster centers $C^*_{D^*}$. It draws $s_0 = \lceil \frac{k}{\eps_0^2}\ln(4k)\rceil$ initial samples and runs Gonzalez's $2$-approximation~\cite{Gonzalez1985} on the active points of each sample $r^{\mathrm{init},u}$ to obtain a representative set $\Gamma(r^{\mathrm{init},u})$ of size at most $k$. For every non-empty $K \subseteq [k]$ and initial tuple $C_0 \in (\bigcup_{u=1}^{s_0} \Gamma(r^{\mathrm{init},u}))^K$, it completes $C_0$ via \textsc{CompleteSparse}, evaluates $\Phi_0 = g_{\mathcal{D}}(C'_0)$ (\Cref{lem:cost-computation}), and loops over $O(\log(k/\eps_0))$ dyadic radius guesses $\rho_\tau$ for $\norm{C_0 - C^*_{D^*}}$. For each $\rho_\tau$, it draws $T$ samples and branches over $([M] \times K) \cup \{\mathrm{skip}\}$ per step to execute projected pseudo-subgradient updates.
\item \textsc{ProbabilisticKCenter} (\Cref{alg:pk-center1+eps}): If $P(L) \le \eps_0$ (the global sparse regime), it solves static weighted $k$-median on $L$ via our coreset-based median subroutine (\Cref{lem:fixed-median} with $K = \emptyset$) repeated $\lceil \log_2(2/\delta)\rceil$ times. Otherwise (the global dense regime), it executes $\lceil \frac{6}{\eps_0}\ln\frac{2}{\delta}\rceil$ independent trials of \textsc{DenseClustersSGD}, completes every candidate tuple via \textsc{CompleteSparse}, and returns the candidate minimizing $g_{\mathcal{D}}(C)$.
\end{enumerate}

\begin{algorithm}[!ht]
\caption{$\textsc{CompleteSparse}(\mathcal{D}, k, \eps_0, C_K)$: Completing Partial Centers on Sparse Clusters}\label{alg:complete-sparse}
\begin{algorithmic}[1]
\Require Distributions $\mathcal{D}$, integer $k \ge 1$, parameter $\eps_0 \in (0, 1/18]$, partial centers $C_K = (c_\ell)_{\ell \in K}$ ($\emptyset \neq K \subseteq [k]$)
\Ensure Completed $k$-tuple of centers $C' \in (\mathbb{R}^d)^k$
\If{$|K| = k$} \Return $C_K$ \EndIf
\State Sort $L = \{q_{(1)}, \dots, q_{(nz)}\}$ in non-decreasing order of $\min_{\ell \in K} \dist(q, c_\ell)$
\State Let $u^* \in \{0, \dots, nz\}$ be minimal with $\sum_{u = u^*+1}^{nz} p_{(u)} \le \eps_0$, and set $\Lf \gets \{q_{(u^*+1)}, \dots, q_{(nz)}\}$
\If{$P(\Lf) = 0$} \Return $C_K$ padded with $k - |K|$ copies of an arbitrary $c_\ell \in C_K$ \EndIf
\State Compute $C_{\mathrm{new}} \in (\mathbb{R}^d)^{k-|K|}$ via $(1 + \eps_0/4)$-approximate fixed-center median on $\Lf$ (\Cref{lem:fixed-median})
\State \Return $C' = (C_K, C_{\mathrm{new}})$
\end{algorithmic}
\end{algorithm}

\begin{algorithm}[!ht]
\caption{$\textsc{DenseClustersSGD}(\mathcal{D}, k, \eps_0)$: Multi-Center Pseudo-Subgradient Descent}\label{alg:k-SGD-1+eps}
\begin{algorithmic}[1]
\Require Distributions $\mathcal{D}$, integer $k \ge 1$, parameter $\eps_0 \in (0, 1/18]$
\Ensure Set $\mathcal{C}'$ of candidate pairs $(K, C_K)$ with $\emptyset \neq K \subseteq [k]$ and $C_K \in (\mathbb{R}^d)^K$
\State $s_0 \gets \left\lceil \frac{k}{\eps_0^2}\ln(4k) \right\rceil$, \quad $T \gets \left\lceil \frac{2304\, k^4}{\eps_0^6} \right\rceil$, \quad $M \gets \left\lceil \frac{\ln(96\, k^2 / \eps_0^3)}{\ln(1 / (2\eps_0^2))} \right\rceil$, \quad $\mathcal{C}' \gets \emptyset$
\State Draw $s_0$ i.i.d.\ samples $r^{\mathrm{init},1}, \dots, r^{\mathrm{init},s_0} \sim \mathcal{D}$ and set $\mathcal{G} \gets \bigcup_{u=1}^{s_0} \Gamma(r^{\mathrm{init},u})$
\For{each non-empty subset $K \subseteq [k]$ and each initial tuple $C_0 \in \mathcal{G}^K$}
    \State $\mathcal{C}' \gets \mathcal{C}' \cup \{(K, C_0)\}$
    \State $C'_0 \gets \textsc{CompleteSparse}(\mathcal{D}, k, \eps_0, C_0)$ and evaluate $\Phi_0 \gets g_{\mathcal{D}}(C'_0)$ via \Cref{lem:cost-computation}
    \If{$\Phi_0 > 0$}
        \For{$\tau = 0, 1, \dots, \left\lceil \log_2\!\left(\frac{24 k^2}{\eps_0^2}\right) \right\rceil$}
            \State $\rho_\tau \gets \frac{12 k^2}{\eps_0^2} \cdot \frac{\Phi_0}{2^\tau}$, \quad $\eta_\tau \gets \frac{\rho_\tau}{\sqrt{T}}$
            \State Draw $T$ i.i.d.\ samples $r^{(1)}, \dots, r^{(T)} \sim \mathcal{D}$
            \For{each choice sequence $(\xi_1, \dots, \xi_T) \in \bigl(([M] \times K) \cup \{\mathrm{skip}\}\bigr)^T$}
                \State $C_0^{\mathrm{cur}} \gets C_0$
                \For{$t = 1$ to $T$}
                    \State Let $q_1, \dots, q_{m_t}$ ($m_t \le M$) be the active $r^{(t)}_i \neq \bot$ farthest from $C_{t-1}^{\mathrm{cur}}$ (ties: smaller $i$)
                    \If{$\xi_t = (m, \ell)$ with $m \le m_t$ and $c_{t-1,\ell}^{\mathrm{cur}} \neq q_m$}
                        \State Set $v \in (\mathbb{R}^d)^K$ by $v_\ell \gets \frac{c_{t-1,\ell}^{\mathrm{cur}} - q_m}{\|c_{t-1,\ell}^{\mathrm{cur}} - q_m\|_2}$ and $v_{\ell'} \gets 0$ ($\forall \ell' \in K \setminus \{\ell\}$)
                        \State $C_t^{\mathrm{cur}} \gets \Pi_{B(C_0, \rho_\tau)}\!\bigl(C_{t-1}^{\mathrm{cur}} - \eta_\tau v\bigr)$
                    \Else
                        \State $C_t^{\mathrm{cur}} \gets C_{t-1}^{\mathrm{cur}}$
                    \EndIf
                    \State $\mathcal{C}' \gets \mathcal{C}' \cup \{(K, C_t^{\mathrm{cur}})\}$
                \EndFor
            \EndFor
        \EndFor
    \EndIf
\EndFor
\State \Return $\mathcal{C}'$
\end{algorithmic}
\end{algorithm}

\begin{algorithm}[!ht]
\caption{$\textsc{ProbabilisticKCenter}(\mathcal{D}, k, \eps, \delta)$: Main $(1+\eps)$-Approximation Scheme}\label{alg:pk-center1+eps}
\begin{algorithmic}[1]
\Require Distributions $\mathcal{D} = (D_1,\dots,D_n)$ on $\mathbb{R}^d \cup \{\bot\}$, integer $k \ge 1$, accuracy $\eps > 0$, failure bound $\delta \in (0,1)$
\Ensure Tuple of centers $\widetilde{C} = (\tilde{c}_1, \dots, \tilde{c}_k) \in (\mathbb{R}^d)^k$
\State $\eps_0 \gets \min(\eps, 1)/18$, \quad $L \gets \{q_{ij} : i \in [n],\, j \in [z]\}$, \quad $\mathcal{C} \gets \emptyset$
\If{$P(L) \le \eps_0$}
    \For{$u = 1$ to $\lceil \log_2(2/\delta) \rceil$}
        \State Compute a $(1 + \eps_0/4)$-approximate weighted $k$-median tuple $C^{(u)}$ on $L$ (\Cref{lem:fixed-median}, $K = \emptyset$)
        \State $\mathcal{C} \gets \mathcal{C} \cup \{C^{(u)}\}$
    \EndFor
    \State \Return $\widetilde{C} \in \argmin_{C \in \mathcal{C}} \cost_{\mathrm{med}}(\mathcal{D}, C)$
\EndIf
\For{$h = 1$ to $\left\lceil \frac{6}{\eps_0}\ln\frac{2}{\delta} \right\rceil$}
    \State $\mathcal{C}' \gets \textsc{DenseClustersSGD}(\mathcal{D}, k, \eps_0)$
    \For{each $(K, C_K) \in \mathcal{C}'$}
        \State $\mathcal{C} \gets \mathcal{C} \cup \bigl\{\textsc{CompleteSparse}(\mathcal{D}, k, \eps_0, C_K)\bigr\}$
    \EndFor
\EndFor
\State \Return $\widetilde{C} \in \argmin_{C \in \mathcal{C}} g_{\mathcal{D}}(C)$ evaluated using \Cref{lem:cost-computation}
\end{algorithmic}
\end{algorithm}

\subparagraph*{The Global Sparse Regime ($P(L) \le \eps_0$).}
When $P(L) \le \eps_0$ (with $P(L) = 0$ trivial), \Cref{lem:sparse-reduction} guarantees that minimizing $\cost_{\mathrm{med}}(\mathcal{D}, C)$ preserves $g_{\mathcal{D}}(C)$ within a factor of $1/(1-\eps_0)$. Each call to \Cref{lem:fixed-median} ($K = \emptyset$, $\eps' = \eps_0/4$) succeeds with probability at least $7/8 \ge 1/2$, so $\lceil \log_2(2/\delta)\rceil$ independent runs boost success to $1 - \delta/2 > 1 - \delta$ and yield approximation $(1 + \eps_0/4)/(1 - \eps_0) \le 1 + 2\eps_0 \le 1 + \eps$ (proved in \Cref{app:framework}).

\begin{restatable}{lemma}{lemsparsecorrect}\label{lem:sparse-correct}
If $P(L) \le \eps_0$, then with probability at least $1 - \delta$, \Cref{alg:pk-center1+eps} returns a center tuple $\widetilde{C} \in (\mathbb{R}^d)^k$ satisfying $g_{\mathcal{D}}(\widetilde{C}) \le (1 + 2\eps_0)\opt \le (1 + \eps)\opt$.
\end{restatable}

\section{Approximating Dense Clusters via Pseudo-Subgradient Descent}\label{sec:dense-sgd}

Assume henceforth that $P(L) > \eps_0$. Recall from~\eqref{def:kstar} the partition $[k] = D^* \cup S^*$ into dense optimal clusters ($\pi_\ell \ge \eps_0^2/k$) and sparse optimal clusters ($\pi_\ell < \eps_0^2/k$).

\subparagraph*{Cluster Hit Probabilities and Sparse Mass.}
Because each $\ell \in D^*$ is hit with probability at least $\eps_0^2/k$ per sample, $s_0 = \lceil \frac{k}{\eps_0^2}\ln(4k)\rceil$ independent samples hit all dense clusters simultaneously with probability at least $3/4$. Conversely, a union bound over $\ell \in S^*$ shows that a sample hits $\bigcup_{\ell \in S^*} \vor(c^*_\ell)$ with probability at most $\eps_0^2$, which via $1 - e^{-P(L_{S^*})} \le \eps_0^2$ bounds the expected number of sparse-cluster points per sample by $2\eps_0^2$ and ensures $D^* \neq \emptyset$. Both proofs appear in \Cref{app:dense-sgd}.

\begin{restatable}{lemma}{lemsamplecluster}\label{lem:sample_per_cluster}
Let $s_0 = \left\lceil \frac{k}{\eps_0^2}\ln(4k) \right\rceil$ and let $\mathbf{R}^{(1)}, \dots, \mathbf{R}^{(s_0)} \stackrel{\mathrm{i.i.d.}}{\sim} \mathcal{D}$. Then
\[
    \Pr{\forall \ell \in D^*,\, \exists u \in [s_0] : V^*_\ell(\mathbf{R}^{(u)}) \neq \emptyset} \;\ge\; \frac{3}{4}.
\]
\end{restatable}

\begin{restatable}{lemma}{lemboundLtwo}\label{lem:bound-L2}
For $\eps_0 \in (0, 1/2)$, the expected number of points from $L_{S^*}$ in $\mathbf{R} \sim \mathcal{D}$ satisfies $\mu_{S^*} := P(L_{S^*}) \le 2\eps_0^2$. In particular, when $P(L) > \eps_0$, we have $D^* \neq \emptyset$.
\end{restatable}

\subparagraph*{Initialization via Gonzalez Representatives.}
For any realization $r$, let $P(r) := \{r_i : i \in [n],\, r_i \neq \bot\} \subseteq \mathbb{R}^d$ be its set of active points. Running Gonzalez's greedy farthest-first traversal~\cite{Gonzalez1985} on $P(r)$ produces a subset $\Gamma(r) \subseteq P(r)$ of size at most $k$ that $2$-approximates the deterministic $k$-center radius of $P(r)$. Since $C^*$ covers $P(r)$ within radius $m(r; C^*)$, $\Gamma(r)$ covers every $q \in P(r)$ within distance $2\,m(r; C^*)$. Whenever $V^*_\ell(r) \neq \emptyset$, choosing any $q \in V^*_\ell(r)$ gives $\norm{q - c^*_\ell} \le m(r; C^*)$ and some $\gamma \in \Gamma(r)$ with $\norm{\gamma - q} \le 2\,m(r; C^*)$, so by the triangle inequality,
\begin{equation}\label{eq:property-gonzales}
    \exists \gamma \in \Gamma(r) \quad\text{such that}\quad \norm{\gamma - c^*_\ell} \;\le\; 3\,m(r; C^*).
\end{equation}
Conditioning on the first sample $u_\ell \in [s_0]$ that hits $\vor(c^*_\ell)$ inflates the expected radius by at most $1/\pi_\ell \le k/\eps_0^2$; summing over $\ell \in D^*$ and applying Markov's inequality yields the following initialization bound (proved in \Cref{app:dense-sgd}).

\begin{restatable}{lemma}{leminit}\label{lem:initialization-1+eps}
Let $s_0 = \left\lceil \frac{k}{\eps_0^2}\ln(4k) \right\rceil$, let $\mathbf{R}^{(1)}, \dots, \mathbf{R}^{(s_0)} \stackrel{\mathrm{i.i.d.}}{\sim} \mathcal{D}$, and let $\mathcal{G} = \bigcup_{u=1}^{s_0} \Gamma(\mathbf{R}^{(u)})$. With probability at least $1/2$, there exists a tuple $C_0 \in \mathcal{G}^{D^*}$ satisfying $\norm{C_0 - C^*_{D^*}} \le \frac{12\,k^2 \cdot \opt}{\eps_0^2}$.
\end{restatable}

\subparagraph*{Oracle-Routed Pseudo-Subgradient and Convergence.}
We prove the geometric inequality driving our multi-center update rule. Even though $C \mapsto m_{D^*}(r; C)$ is non-convex for $|D^*| > 1$, routing the step for the farthest dense point $r_j \in L_{D^*}$ exclusively to its optimal Voronoi index $\ell^* = \sigma^*(r_j) \in D^*$ recovers a subgradient-like inner-product bound against $C^*_{D^*}$.

\begin{lemma}\label{lem:update_function}
Fix a realization $r$ with $\{i \in [n] : r_i \in L_{D^*}\} \neq \emptyset$ and a tuple $C = (c_\ell)_{\ell \in D^*} \in (\mathbb{R}^d)^{D^*}$. Let $j \in [n]$ satisfy $r_j \in L_{D^*}$ and $\min_{\ell \in D^*} \dist(r_j, c_\ell) = m_{D^*}(r; C)$, and let $\ell^* := \sigma^*(r_j) \in D^*$. Define $v = (v_\ell)_{\ell \in D^*} \in (\mathbb{R}^d)^{D^*}$ by $v_{\ell^*} := \frac{c_{\ell^*} - r_j}{\norm{c_{\ell^*} - r_j}}$ if $c_{\ell^*} \neq r_j$ (and $v_{\ell^*} := 0$ if $c_{\ell^*} = r_j$), and $v_\ell := 0$ for all $\ell \in D^* \setminus \{\ell^*\}$. Then $\norm{v} \le 1$ and
\[
    \bigl\langle v,\, C - C^*_{D^*} \bigr\rangle \;\ge\; m_{D^*}(r; C) - m_{D^*}(r; C^*_{D^*}).
\]
\end{lemma}

\begin{proof}
If $c_{\ell^*} = r_j$, then $v = 0$ and $m_{D^*}(r; C) = \min_{\ell \in D^*} \dist(r_j, c_\ell) = 0$, so $\langle v, C - C^*_{D^*} \rangle = 0 \ge -m_{D^*}(r; C^*_{D^*}) = m_{D^*}(r; C) - m_{D^*}(r; C^*_{D^*})$. Otherwise $c_{\ell^*} \neq r_j$ and $\norm{v} = \norm{v_{\ell^*}} = 1$. Writing $c_{\ell^*} - c^*_{\ell^*} = (c_{\ell^*} - r_j) - (c^*_{\ell^*} - r_j)$ and applying Cauchy--Schwarz gives
\begin{align*}
    \bigl\langle v,\, C - C^*_{D^*} \bigr\rangle
    &\;=\; \norm{c_{\ell^*} - r_j} - \frac{\langle c_{\ell^*} - r_j,\, c^*_{\ell^*} - r_j \rangle}{\norm{c_{\ell^*} - r_j}}
    \;\ge\; \norm{c_{\ell^*} - r_j} - \norm{c^*_{\ell^*} - r_j}\\
    &\;\ge\; m_{D^*}(r; C) - m_{D^*}(r; C^*_{D^*}),
\end{align*}
since $\norm{c_{\ell^*} - r_j} \ge \min_{\ell \in D^*} \norm{c_\ell - r_j} = m_{D^*}(r; C)$ and, as $r_j \in \vor(c^*_{\ell^*})$, $\norm{c^*_{\ell^*} - r_j} \le m_{D^*}(r; C^*_{D^*})$.
\end{proof}

In \Cref{alg:k-SGD-1+eps}, when $K = D^*$ and $\rho \ge \norm{C_0 - C^*_{D^*}}$, one enumerated sequence $(\xi^*_1, \dots, \xi^*_T)$ always picks the first dense-cluster point among the $m_t \le M$ farthest active entries of $r^{(t)}$ together with its optimal index $\sigma^*(q_{m^*_t}) \in D^*$ (or $\mathrm{skip}$ if none lies in $L_{D^*}$). Whenever fewer than $M$ points of $L_{S^*}$ appear in $r^{(t)}$, this choice either applies \Cref{lem:update_function} or skips an empty dense realization; in the masking event where at least $M$ sparse points appear (probability at most $(2\eps_0^2)^M / M!$ by \Cref{lem:bound-L2}), projection onto $B(C_0, \rho)$ caps the single-step regret at $2\rho$. Telescoping over $T$ steps yields \Cref{lem:expected_output-1+eps} (proved in \Cref{app:dense-sgd}).

\begin{restatable}{lemma}{lemexpectedoutput}\label{lem:expected_output-1+eps}
Fix any $C_0 \in (\mathbb{R}^d)^{D^*}$ and any $\rho \ge \norm{C_0 - C^*_{D^*}}$. In \Cref{alg:k-SGD-1+eps}, let $\mathcal{C}^*_{\mathrm{traj}} \subseteq \mathcal{C}'$ be the set of candidate pairs for $K = D^*$ generated during the iteration for $(D^*, C_0, \rho)$ with step size $\eta = \rho / \sqrt{T}$ over i.i.d.\ samples $\mathbf{R}^{(1)}, \dots, \mathbf{R}^{(T)} \sim \mathcal{D}$. Then $\widetilde{C}' \in \argmin_{(D^*, C) \in \mathcal{C}^*_{\mathrm{traj}}} g_{D^*}(C)$ satisfies
\[
    \Ex{g_{D^*}(\widetilde{C}')} - g_{D^*}(C^*_{D^*}) \;\le\; \frac{\rho}{\sqrt{T}} + 2\rho \cdot \frac{(2\eps_0^2)^M}{M!}.
\]
\end{restatable}

\section{Completing Sparse Clusters and Proof of \texorpdfstring{\Cref{thm:main1pluseps}}{Theorem 1.2}}\label{sec:extension}

We now analyze $\textsc{CompleteSparse}$ (\Cref{alg:complete-sparse}) and assemble all components to prove \Cref{thm:main1pluseps}; omitted proofs from this section appear in \Cref{app:extension}.

\subparagraph*{Weighted Median Subroutine and Distance-Pruned Completion.}
To place $k' = k - |K|$ new centers on $S \subseteq L$ while keeping a (possibly empty) tuple $C_K$ of $|K| < k$ centers fixed, observe that any strong $(1 \pm \eps'/4)$-coreset $(S_{\mathrm{core}}, u)$ of size $\tilde{O}(k/\eps'^4)$ for unconstrained weighted Euclidean $k$-median on $(S, p)$~\cite{FeldmanL11,CohenAddadSS21} preserves $\cost_{\mathrm{med}}(\mathcal{D}_S, (C_K, C))$ for every $C \in (\mathbb{R}^d)^{k'}$, because $(C_K, C)$ has $|K| + k' = k$ centers. Enumerating all $(k'+1)$-partitions of $S_{\mathrm{core}}$ and solving convex $1$-median on each new cluster via deterministic subgradient descent~\cite{nesterov2004} avoids any weight-scaling blowup and proves \Cref{lem:fixed-median} (see \Cref{app:extension}).

\begin{restatable}{lemma}{lemfixedmedian}\label{lem:fixed-median}
Let $S \subseteq L$ satisfy $P(S) \ge 0$, let $K \subseteq [k]$ with $0 \le |K| < k$, let $C_K = (c_\ell)_{\ell \in K} \in (\mathbb{R}^d)^K$ (empty when $K = \emptyset$), let $k' := k - |K|$, and let $\eps' \in (0, 1/4]$. In $\tilde{O}(|S|kd) + 2^{\tilde{O}(k/\eps'^4)} \cdot d$ time, we can compute $C_{\mathrm{new}} \in (\mathbb{R}^d)^{k'}$ such that, with probability at least $7/8$, $C' = (C_K, C_{\mathrm{new}}) \in (\mathbb{R}^d)^k$ satisfies
\[
    \cost_{\mathrm{med}}(\mathcal{D}_S, C') \;\le\; (1 + \eps') \min_{C \in (\mathbb{R}^d)^{k'}} \cost_{\mathrm{med}}\bigl(\mathcal{D}_S, (C_K, C)\bigr).
\]
\end{restatable}

We now prove the main extension guarantee of $\textsc{CompleteSparse}$ (\Cref{alg:complete-sparse}), bounding both the tail median reduction on $\Lf$ and the misclassified sparse locations in $\Ln$.

\begin{lemma}\label{lem:finding partition}
Assume $P(L) > \eps_0$ and $\eps_0 \in (0, 1/18]$. Let $C'_{D^*} \in (\mathbb{R}^d)^{D^*}$ satisfy $g_{D^*}(C'_{D^*}) \le (1 + \alpha)\,g_{D^*}(C^*_{D^*}) + \beta\,\opt$ for some $\alpha, \beta \ge 0$. With probability at least $7/8$, running \Cref{alg:complete-sparse} on $(\mathcal{D}, k, \eps_0, C'_{D^*})$ returns $C' \in (\mathbb{R}^d)^k$ satisfying $g_{\mathcal{D}}(C') \le (1 + 12\eps_0)(1 + \alpha + \beta)\,\opt$.
\end{lemma}

\begin{proof}
If $|D^*| = k$, then $S^* = \emptyset$, $L_{D^*} = L$, and $C' = C'_{D^*}$ satisfies $g_{\mathcal{D}}(C') = g_{D^*}(C'_{D^*}) \le (1 + \alpha + \beta)\opt$ deterministically. Assume now that $1 \le |D^*| < k$ (recall $D^* \neq \emptyset$ by \Cref{lem:bound-L2}), and set $k' := k - |D^*| = |S^*|$.

Let $\Ln := L \setminus \Lf = \{q_{(1)}, \dots, q_{(u^*)}\}$ be the prefix removed in Line~3 of \Cref{alg:complete-sparse}. Since $P(L) > \eps_0$, we have $u^* \ge 1$ ($\Ln \neq \emptyset$), and by minimality of $u^*$, $\sum_{u=u^*}^{nz} p_{(u)} > \eps_0$. Partitioning $L = (L_{D^*} \cap \Ln) \cup (L_{S^*} \cap \Ln) \cup \Lf$, subadditivity of $\max$ and monotonicity $\min_{c \in C'} \dist(\cdot, c) \le \min_{c \in C'_{D^*}} \dist(\cdot, c)$ yield
\begin{equation}\label{eq:decomposed_cost}
    g_{\mathcal{D}}(C') \;\le\; g_{\mathcal{D}_{L_{D^*} \cap \Ln}}(C'_{D^*}) + g_{\mathcal{D}_{L_{S^*} \cap \Ln}}(C'_{D^*}) + g_{\mathcal{D}_{\Lf}}(C').
\end{equation}

We first bound $g_{\mathcal{D}_{L_{S^*} \cap \Ln}}(C'_{D^*})$. Let $q^* := q_{(u^*)} \in \Ln$ and $\Delta := \min_{c \in C'_{D^*}} \dist(q^*, c) = \max_{q \in \Ln} \min_{c \in C'_{D^*}} \dist(q, c)$. Because every location in $L_{S^*} \cap \Ln$ lies within distance $\Delta$ of $C'_{D^*}$ and $\Pru{\mathbf{R}\sim\mathcal{D}}{\exists i : \mathbf{R}_i \in L_{S^*}} \le \sum_{\ell \in S^*} \pi_\ell \le \eps_0^2$,
\[
    g_{\mathcal{D}_{L_{S^*} \cap \Ln}}(C'_{D^*}) \;\le\; \Delta \cdot \Pru{\mathbf{R} \sim \mathcal{D}}{\exists i \in [n] : \mathbf{R}_i \in L_{S^*} \cap \Ln} \;\le\; \eps_0^2 \Delta.
\]
Conversely, let $L_\Delta := \{q \in L : \min_{c \in C'_{D^*}} \dist(q, c) \ge \Delta\}$. Since $\{q_{(1)}, \dots, q_{(nz)}\}$ is sorted by non-decreasing distance to $C'_{D^*}$, $\{q^*\} \cup \Lf = \{q_{(u^*)}, \dots, q_{(nz)}\} \subseteq L_\Delta$, so $P(L_\Delta) \ge \sum_{u=u^*}^{nz} p_{(u)} > \eps_0$. By \Cref{lem:bound-L2}, $P(L_{S^*}) \le 2\eps_0^2$, and hence
\[
    P(L_{D^*} \cap L_\Delta) \;\ge\; P(L_\Delta) - P(L_{S^*}) \;>\; \eps_0 - 2\eps_0^2 \;\ge\; \frac{\eps_0}{2} \qquad (\text{since } \eps_0 \le 1/18 < 1/4).
\]
Using $1 - x \le e^{-x}$ per coordinate and $1 - e^{-x} \ge x/2$ for $x \in [0, 1]$, we lower-bound $g_{D^*}(C'_{D^*})$ by
\begin{align*}
    g_{D^*}(C'_{D^*}) &\ge \Delta \cdot \Pru{\mathbf{R} \sim \mathcal{D}}{\exists i \in [n] : \mathbf{R}_i \in L_{D^*} \cap L_\Delta}
    = \Delta \left(1 - \prod_{i=1}^n \bigl(1 - P_i(L_{D^*} \cap L_\Delta)\bigr)\right)\\
    &\ge \Delta \cdot \bigl(1 - e^{-P(L_{D^*} \cap L_\Delta)}\bigr) \;\ge\; \Delta \cdot \bigl(1 - e^{-\eps_0/2}\bigr) \;\ge\; \frac{\eps_0}{4}\,\Delta,
\end{align*}
which gives
\begin{equation}\label{eq:L_K_2-near-bound}
    g_{\mathcal{D}_{L_{S^*} \cap \Ln}}(C'_{D^*}) \;\le\; \eps_0^2 \Delta \;\le\; 4\eps_0 \, g_{D^*}(C'_{D^*}).
\end{equation}

Next, we bound $g_{\mathcal{D}_{\Lf}}(C')$. If $P(\Lf) = 0$, then $g_{\mathcal{D}_{\Lf}}(C') = 0$ deterministically. Otherwise $0 < P(\Lf) \le \eps_0$, and by \Cref{lem:fixed-median} (with $\eps' = \eps_0/4$), with probability at least $7/8$ the tuple $C'$ satisfies $\cost_{\mathrm{med}}(\mathcal{D}_{\Lf}, C') \le (1 + \eps_0/4)\cost_{\mathrm{med}}(\mathcal{D}_{\Lf}, (C'_{D^*}, C^*_{S^*}))$. Decomposing $\Lf = (L_{D^*} \cap \Lf) \cup (L_{S^*} \cap \Lf)$ and applying \Cref{lem:sparse-reduction} (using $P(L_{D^*} \cap \Lf) \le \eps_0$, $P(L_{S^*} \cap \Lf) \le \eps_0$, and $\frac{1 + \eps_0/4}{1 - \eps_0} \le 1 + 2\eps_0$ for $\eps_0 \le 1/18$), we obtain
\begin{align}
    g_{\mathcal{D}_{\Lf}}(C') &\le \cost_{\mathrm{med}}(\mathcal{D}_{\Lf}, C')\nonumber\\
    &\le (1 + \eps_0/4)\Bigl(\cost_{\mathrm{med}}(\mathcal{D}_{L_{D^*} \cap \Lf}, C'_{D^*}) + \cost_{\mathrm{med}}(\mathcal{D}_{L_{S^*} \cap \Lf}, C^*_{S^*})\Bigr)\nonumber\\
    &\le (1 + 2\eps_0)\, g_{\mathcal{D}_{L_{D^*} \cap \Lf}}(C'_{D^*}) + (1 + 2\eps_0)\, g_{\mathcal{D}_{L_{S^*} \cap \Lf}}(C^*_{S^*}).\label{eq:L_far-bound}
\end{align}

Substituting~\eqref{eq:L_K_2-near-bound} and~\eqref{eq:L_far-bound} into~\eqref{eq:decomposed_cost}, and applying \Cref{cl:merge_subsets} to $L_{D^*} = (L_{D^*} \cap \Ln) \cup (L_{D^*} \cap \Lf)$ with $P(L_{D^*} \cap \Lf) \le P(\Lf) \le \eps_0$, yields
\begin{align*}
    g_{\mathcal{D}}(C') &\le (1 + 2\eps_0)\Bigl(g_{\mathcal{D}_{L_{D^*} \cap \Ln}}(C'_{D^*}) + g_{\mathcal{D}_{L_{D^*} \cap \Lf}}(C'_{D^*})\Bigr)\\
    &\qquad + 4\eps_0\, g_{D^*}(C'_{D^*}) + (1 + 2\eps_0)\, g_{S^*}(C^*_{S^*})\\
    &\le \bigl((1 + 2\eps_0)(1 + \eps_0) + 4\eps_0\bigr)\, g_{D^*}(C'_{D^*}) + (1 + 2\eps_0)\, g_{S^*}(C^*_{S^*})\\
    &\le (1 + 8\eps_0)\, g_{D^*}(C'_{D^*}) + (1 + 2\eps_0)\, g_{S^*}(C^*_{S^*}).
\end{align*}
Using $g_{D^*}(C'_{D^*}) \le (1 + \alpha)g_{D^*}(C^*_{D^*}) + \beta\,\opt$, recalling $g_{D^*}(C^*_{D^*}) = g_{\mathcal{D}_{L_{D^*}}}(C^*)$ and $g_{S^*}(C^*_{S^*}) = g_{\mathcal{D}_{L_{S^*}}}(C^*)$, and applying \Cref{cl:merge_subsets} to $L = L_{D^*} \cup L_{S^*}$ with $P(L_{S^*}) \le 2\eps_0^2$, we conclude that for $\eps_0 \in (0, 1/18]$,
\begin{align*}
    &g_{\mathcal{D}}(C') \;\le\; (1 + 8\eps_0)(1 + \alpha)\Bigl(g_{\mathcal{D}_{L_{D^*}}}(C^*) + g_{\mathcal{D}_{L_{S^*}}}(C^*)\Bigr) + (1 + 8\eps_0)\beta\,\opt\\
    &\;\le\; (1 + 8\eps_0)(1 + 2\eps_0^2)(1 + \alpha)\,\opt + (1 + 8\eps_0)\beta\,\opt
    \;\le\; (1 + 12\eps_0)(1 + \alpha + \beta)\,\opt.\qedhere
\end{align*}
\end{proof}

\subparagraph*{Scale Calibration, Dense-Regime Guarantee, and Running Time.}
When $C_0 \in \mathcal{G}^{D^*}$ satisfies \Cref{lem:initialization-1+eps}, \Cref{lem:finding partition} implies that $\Phi_0 = g_{\mathcal{D}}(C'_0)$ in Line~5 of \Cref{alg:k-SGD-1+eps} satisfies $\opt \le \Phi_0 < \frac{24k^2}{\eps_0^2}\opt$ with probability at least $7/8$. Hence some dyadic guess $\tau^*$ yields $\norm{C_0 - C^*_{D^*}} \le \rho_{\tau^*} < \frac{24k^2}{\eps_0^2}\opt$, and our choices of $T$ and $M$ make both error terms in \Cref{lem:expected_output-1+eps} at most $\frac{\eps_0}{2}\opt$ (proved in \Cref{app:extension}).

\begin{restatable}{lemma}{lemsgdcal}\label{lem:sgd-calibrated}
Assume $P(L) > \eps_0$ and $\eps_0 \in (0, 1/18]$. In a single call to \Cref{alg:k-SGD-1+eps}, with probability at least $7/16$ over initialization and completion (event $E_{\mathrm{cal}}$), the output $\mathcal{C}'$ contains $(D^*, \widetilde{C}')$ satisfying $\Ex{g_{D^*}(\widetilde{C}') \mid E_{\mathrm{cal}}} \le g_{D^*}(C^*_{D^*}) + \eps_0\,\opt$.
\end{restatable}

\begin{proposition}\label{lem:dense-root-two}
If $P(L) > \eps_0$, then with probability at least $1 - \delta$, \Cref{alg:pk-center1+eps} returns a center tuple $\widetilde{C} \in (\mathbb{R}^d)^k$ satisfying $g_{\mathcal{D}}(\widetilde{C}) \le (1 + \eps)\opt$.
\end{proposition}

\begin{proof}
Consider a single outer iteration $h$ of Lines~7--10 in \Cref{alg:pk-center1+eps}. By \Cref{lem:sgd-calibrated}, $\Pr{E_{\mathrm{cal}}} \ge 7/16$, and conditioned on $E_{\mathrm{cal}}$, $\mathcal{C}'$ contains $(D^*, \widetilde{C}')$ with $\Ex{g_{D^*}(\widetilde{C}') \mid E_{\mathrm{cal}}} \le B := g_{D^*}(C^*_{D^*}) + \eps_0\opt$. Since $g_{D^*}(\widetilde{C}') \ge 0$, if $B = 0$ then $g_{D^*}(\widetilde{C}') = 0$ almost surely; if $B > 0$, Markov's inequality gives
\[
    \Pr{g_{D^*}(\widetilde{C}') > (1 + \eps_0)B \;\middle|\; E_{\mathrm{cal}}} \;\le\; \frac{\Ex{g_{D^*}(\widetilde{C}') \mid E_{\mathrm{cal}}}}{(1 + \eps_0)B} \;\le\; \frac{1}{1 + \eps_0},
\]
so $g_{D^*}(\widetilde{C}') \le (1 + \eps_0)g_{D^*}(C^*_{D^*}) + \eps_0(1 + \eps_0)\opt$ holds with conditional probability at least $1 - \frac{1}{1+\eps_0} = \frac{\eps_0}{1+\eps_0} \ge \frac{\eps_0}{2}$. Conditioned on this event, Line~10 invokes \Cref{alg:complete-sparse} on $(\mathcal{D}, k, \eps_0, \widetilde{C}')$, which by \Cref{lem:finding partition} (with $\alpha = \eps_0$, $\beta = \eps_0(1+\eps_0)$, and $\eps_0 \le 1/18$) produces with probability at least $7/8$ a completed tuple $\widetilde{C}'' \in \mathcal{C}$ satisfying
\[
    g_{\mathcal{D}}(\widetilde{C}'') \;\le\; (1 + 12\eps_0)\bigl(1 + 2\eps_0 + \eps_0^2\bigr)\opt \;\le\; (1 + 18\eps_0)\opt \;\le\; (1 + \eps)\opt,
\]
since $(1 + 12x)(1 + 2x + x^2) = 1 + 14x + 25x^2 + 12x^3 \le 1 + 18x$ for all $x \in [0, 1/18]$.

Combining the three stages, a single outer iteration $h$ places a $(1+\eps)$-approximate solution in $\mathcal{C}$ with probability at least $\frac{7}{16} \cdot \frac{\eps_0}{2} \cdot \frac{7}{8} = \frac{49}{256}\eps_0 > \frac{\eps_0}{6}$. Across $H = \lceil \frac{6}{\eps_0}\ln\frac{2}{\delta} \rceil$ independent outer iterations, the probability that no iteration succeeds is at most $(1 - \eps_0/6)^H \le e^{-(\eps_0/6)H} \le \delta/2 < \delta$. Finally, Line~11 evaluates $g_{\mathcal{D}}(C)$ exactly for every $C \in \mathcal{C}$ (\Cref{lem:cost-computation}) and returns $\widetilde{C} \in \argmin_{C \in \mathcal{C}} g_{\mathcal{D}}(C)$, ensuring $g_{\mathcal{D}}(\widetilde{C}) \le (1+\eps)\opt$.
\end{proof}

\begin{restatable}{lemma}{lemruntime}\label{lem:runtime-1+eps}
For $\eps \in (0, 1)$ and $\delta \in (0, 1)$, the running time of \Cref{alg:pk-center1+eps} is 
$    2^{\tilde{O}(k^4/\eps^6)} \cdot \tilde{O}\bigl(nzd \cdot \log(2/\delta)\bigr),$ 
where $\tilde{O}(\cdot)$ suppresses factors polylogarithmic in $n, z, d, k$, and $1/\eps$.
\end{restatable}

\begin{proof}[Proof of \Cref{thm:main1pluseps}]
With probability at least $1 - \delta$, \Cref{alg:pk-center1+eps} returns $\widetilde{C}$ with $g_{\mathcal{D}}(\widetilde{C}) \le (1+\eps)\opt(\mathcal{D}, k)$ by \Cref{lem:sparse-correct} when $P(L) \le \eps_0$ and by \Cref{lem:dense-root-two} when $P(L) > \eps_0$. For $\eps \in (0, 1)$, the running time bound holds by \Cref{lem:runtime-1+eps}; for $\eps \ge 1$, \eqref{eq:eps0-def} sets $\eps_0 = 1/18$ (equivalent to running with $\eps' = 1$, giving $(1 + 18\eps_0)\opt = 2\,\opt \le (1+\eps)\opt$), in $2^{\tilde{O}(k^4)} \cdot \tilde{O}(nzd\log(2/\delta))$ time.
\end{proof}

\section*{Acknowledgements}

Alexander Munteanu was supported by the German Research Foundation (DFG) - grant MU 4662/2-1 (535889065) and by the TU Dortmund - Center for Data Science and Simulation (DoDaS).

\bibliography{references}

\appendix
\nolinenumbers
\captionsetup{textformat=simple}

\section{Missing Proofs of \texorpdfstring{\Cref{sec:preliminaries}}{Section 2}}\label{app:preliminaries}

\lemcostcomp*
\begin{proof}
Let $X_i := \min_{\ell \in [k]} \dist(\mathbf{R}_i, c_\ell)$ for each $i \in [n]$ and $X := \max_{i \in [n]} X_i$, so that $g_{\mathcal{D}}(C) = \Ex{X}$. Computing $d_{ij} := \min_{\ell \in [k]} \dist(q_{ij}, c_\ell)$ for all $i \in [n]$ and $j \in [z]$ takes $O(nzkd)$ time. The support of $X$ is contained in $\{0\} \cup \{d_{ij} : i \in [n], j \in [z]\}$, which has size $m \le nz + 1$. Sorting the pairs $(i,j)$ in non-decreasing order of $d_{ij}$ takes $O(nz \log(nz))$ time and yields the strictly increasing sequence of distinct support values $0 = x_0 < x_1 < \dots < x_{m-1}$.

By independence of $\mathbf{R}_1, \dots, \mathbf{R}_n$, for every threshold $x \ge 0$,
\begin{equation}\label{e:exp_max}
    F(x) \;:=\; \Pr{X \le x} \;=\; \prod_{i=1}^n F_i(x), \qquad\text{where}\qquad F_i(x) \;:=\; \Pr{X_i \le x}.
\end{equation}
We initialize $F_i(0) \gets p_{i0} + \sum_{j \in [z] : d_{ij} = 0} p_{ij}$ for each $i \in [n]$ in $O(nz)$ total time. To maintain $F(x) = \prod_{i=1}^n F_i(x)$ across successive thresholds $x_0, x_1, \dots, x_{m-1}$ without dividing by zero when some $F_i(x) = 0$, we maintain two scalars: the count $\zeta := |\{i \in [n] : F_i(x) = 0\}|$ of zero factors and the product $\Pi_+ := \prod_{i \in [n] : F_i(x) > 0} F_i(x)$ of positive factors, so that $F(x) = 0$ if $\zeta > 0$ and $F(x) = \Pi_+$ if $\zeta = 0$. When advancing from $x_{u-1}$ to $x_u$, for each location $q_{ij}$ with $d_{ij} = x_u$ (and $p_{ij} > 0$), we update $F_i$ from $F_i^{\mathrm{old}}$ to $F_i^{\mathrm{new}} = F_i^{\mathrm{old}} + p_{ij}$: if $F_i^{\mathrm{old}} = 0$, we decrement $\zeta \gets \zeta - 1$ and set $\Pi_+ \gets \Pi_+ \cdot F_i^{\mathrm{new}}$; otherwise we set $\Pi_+ \gets \Pi_+ \cdot (F_i^{\mathrm{new}} / F_i^{\mathrm{old}})$. Each of the $nz$ locations triggers at most one $O(1)$-time update, so all CDF values $F(x_0), \dots, F(x_{m-1})$ are obtained in $O(nz)$ time after sorting. Finally,
\[
    g_{\mathcal{D}}(C) \;=\; \sum_{u=1}^{m-1} x_u \cdot \bigl(F(x_u) - F(x_{u-1})\bigr)
\]
is computed in $O(m) = O(nz)$ time, giving $O(nzkd + nz \log(nz))$ time overall.
\end{proof}

\lemsparsered*
\begin{proof}
Fix $C = (c_1, \dots, c_k) \in (\mathbb{R}^d)^k$. For every realization of $\mathbf{R}$, $\max_{i \in [n]} \min_{\ell \in [k]} \dist(\mathbf{R}_i, c_\ell)$ is at most $\sum_{i=1}^n \min_{\ell \in [k]} \dist(\mathbf{R}_i, c_\ell)$; taking expectations yields $g_{\mathcal{D}}(C) \le \cost_{\mathrm{med}}(\mathcal{D}, C)$.

For the lower bound, for each $i \in [n]$, let $E_i$ be the event that $\mathbf{R}_{i'} = \bot$ for all $i' \in [n] \setminus \{i\}$. Although $E_1, \dots, E_n$ overlap on the all-null outcome $\mathbf{R} = (\bot, \dots, \bot)$, the random variable $X := \max_{u \in [n]} \min_{\ell \in [k]} \dist(\mathbf{R}_u, c_\ell)$ vanishes on $\mathbf{R} = (\bot, \dots, \bot)$, whereas the events $\{E_i \cap \{\mathbf{R}_i \neq \bot\}\}_{i \in [n]}$ are pairwise disjoint. Hence $\sum_{i=1}^n \ind{E_i} \cdot X \le X$ holds deterministically, and on $E_i$ we have $X = \min_{\ell \in [k]} \dist(\mathbf{R}_i, c_\ell)$. Moreover, by independence of $(\mathbf{R}_{i'})_{i' \neq i}$ from $\mathbf{R}_i$ and the union bound,
\[
    \Pr{E_i} \;=\; 1 - \Pr{\bigcup_{i' \neq i} \{\mathbf{R}_{i'} \neq \bot\}} \;\ge\; 1 - \sum_{i' \neq i} P_{i'}(L) \;\ge\; 1 - P(L) \;\ge\; 1 - \eps'.
\]
Therefore,
\begin{align*}
    g_{\mathcal{D}}(C) &\;\ge\; \sum_{i=1}^n \Exu{\mathbf{R} \sim \mathcal{D}}{\ind{E_i} \cdot \min_{\ell \in [k]} \dist(\mathbf{R}_i, c_\ell)}
    \;=\; \sum_{i=1}^n \Pr{E_i} \cdot \Exu{\mathbf{R}_i \sim D_i}{\min_{\ell \in [k]} \dist(\mathbf{R}_i, c_\ell)}\\
    &\;\ge\; (1 - \eps') \sum_{i=1}^n \Exu{\mathbf{R}_i \sim D_i}{\min_{\ell \in [k]} \dist(\mathbf{R}_i, c_\ell)} \;=\; (1 - \eps')\,\cost_{\mathrm{med}}(\mathcal{D}, C).\qedhere
\end{align*}
\end{proof}

\lemmerge*
\begin{proof}
For any $S \subseteq L$, let $h(\mathbf{R}; S) := \max_{u \in [n]} \min_{\ell \in K} \dist(\mathbf{R}_u, c_\ell) \cdot \ind{\mathbf{R}_u \in S}$, and for each $i \in [n]$, let $h_{-i}(\mathbf{R}; S) := \max_{u \in [n]\setminus\{i\}} \min_{\ell \in K} \dist(\mathbf{R}_u, c_\ell) \cdot \ind{\mathbf{R}_u \in S}$. Using $a + b = \max(a,b) + \min(a,b)$ and $\max\bigl(h(\mathbf{R}; L_1), h(\mathbf{R}; L_2)\bigr) = h(\mathbf{R}; L_1 \cup L_2)$, linearity of expectation gives
\begin{equation}\label{eq:merge-split}
    g_{\mathcal{D}_{L_1}}(C) + g_{\mathcal{D}_{L_2}}(C) \;=\; g_{\mathcal{D}_{L_1 \cup L_2}}(C) + \Exu{\mathbf{R} \sim \mathcal{D}}{\min\bigl(h(\mathbf{R}; L_1),\, h(\mathbf{R}; L_2)\bigr)}.
\end{equation}
Notice that $\min(h(\mathbf{R}; L_1), h(\mathbf{R}; L_2)) = 0$ unless $\mathbf{R}_i \in L_2$ for some $i \in [n]$, so
\[
    \min\bigl(h(\mathbf{R}; L_1),\, h(\mathbf{R}; L_2)\bigr) \;\le\; \sum_{i=1}^n h(\mathbf{R}; L_1) \cdot \ind{\mathbf{R}_i \in L_2}.
\]
Fix $i \in [n]$. Because $L_1 \cap L_2 = \emptyset$, the event $\mathbf{R}_i \in L_2$ implies $\mathbf{R}_i \notin L_1$, and therefore $h(\mathbf{R}; L_1) \cdot \ind{\mathbf{R}_i \in L_2} = h_{-i}(\mathbf{R}; L_1) \cdot \ind{\mathbf{R}_i \in L_2}$. Since $h_{-i}(\mathbf{R}; L_1)$ depends only on $(\mathbf{R}_u)_{u \neq i}$, it is independent of $\ind{\mathbf{R}_i \in L_2}$, and satisfies $h_{-i}(\mathbf{R}; L_1) \le h(\mathbf{R}; L_1) \le h(\mathbf{R}; L_1 \cup L_2)$. Taking expectations and summing over $i \in [n]$ gives
\[
    \Exu{\mathbf{R} \sim \mathcal{D}}{\min\bigl(h(\mathbf{R}; L_1),\, h(\mathbf{R}; L_2)\bigr)}
    \;\le\; \sum_{i=1}^n \Ex{h_{-i}(\mathbf{R}; L_1)} \cdot \Pr{\mathbf{R}_i \in L_2}
    \;\le\; P(L_2) \cdot g_{\mathcal{D}_{L_1 \cup L_2}}(C).
\]
Substituting this bound into~\eqref{eq:merge-split} completes the proof.
\end{proof}

\section{Missing Proofs of \texorpdfstring{\Cref{sec:framework}}{Section 3}}\label{app:framework}

\lemsparsecorrect*
\begin{proof}
If $P(L) = 0$, then every sample is $(\bot, \dots, \bot)$ almost surely and any $k$-tuple achieves $g_{\mathcal{D}}(\widetilde{C}) = 0 = \opt$. Suppose $0 < P(L) \le \eps_0$. In Lines~3--5 of \Cref{alg:pk-center1+eps}, each iteration $u \in \bigl[\lceil \log_2(2/\delta) \rceil\bigr]$ invokes \Cref{lem:fixed-median} with $S = L$, $K = \emptyset$, and $\eps' = \eps_0/4 \le 1/72 < 1/4$, producing a tuple $C^{(u)} \in (\mathbb{R}^d)^k$ satisfying $\cost_{\mathrm{med}}(\mathcal{D}, C^{(u)}) \le (1 + \eps_0/4)\min_{C \in (\mathbb{R}^d)^k} \cost_{\mathrm{med}}(\mathcal{D}, C)$ with probability at least $7/8 \ge 1/2$. Across $\lceil \log_2(2/\delta) \rceil \ge 1$ independent runs, the probability that every run fails is at most $(1/2)^{\lceil \log_2(2/\delta) \rceil} \le \delta/2 < \delta$. When at least one run succeeds, the tuple $\widetilde{C} \in \argmin_{C \in \mathcal{C}} \cost_{\mathrm{med}}(\mathcal{D}, C)$ returned in Line~6 satisfies $\cost_{\mathrm{med}}(\mathcal{D}, \widetilde{C}) \le (1 + \eps_0/4)\,\cost_{\mathrm{med}}(\mathcal{D}, C^*)$. Applying \Cref{lem:sparse-reduction} with $\eps' = \eps_0 \le 1/18$ yields
\[
    g_{\mathcal{D}}(\widetilde{C}) \;\le\; \cost_{\mathrm{med}}(\mathcal{D}, \widetilde{C})
    \;\le\; \frac{1 + \eps_0/4}{1 - \eps_0}\, g_{\mathcal{D}}(C^*)
    \;\le\; (1 + 2\eps_0)\opt \;\le\; (1 + \eps)\opt,
\]
since $(1 + x/4)/(1 - x) \le 1 + 2x$ for all $x \in [0, 3/8]$.
\end{proof}

\section{Missing Proofs of \texorpdfstring{\Cref{sec:dense-sgd}}{Section 4}}\label{app:dense-sgd}

\lemsamplecluster*
\begin{proof}
For any fixed $\ell \in D^*$, we have $\pi_\ell \ge \eps_0^2 / k$, so by independence across $u \in [s_0]$,
\[
    \Pr{\forall u \in [s_0] : V^*_\ell(\mathbf{R}^{(u)}) = \emptyset} \;=\; (1 - \pi_\ell)^{s_0} \;\le\; e^{-\pi_\ell s_0} \;\le\; e^{-(\eps_0^2/k) s_0} \;\le\; \frac{1}{4k}.
\]
A union bound over all $|D^*| \le k$ indices in $D^*$ bounds the failure probability by $k \cdot \frac{1}{4k} = \frac{1}{4}$.
\end{proof}

\lemboundLtwo*
\begin{proof}
Let $\mathbf{Y}_i := \ind{\mathbf{R}_i \in L_{S^*}}$ and $\mathbf{Y} := \sum_{i=1}^n \mathbf{Y}_i$, so $\mu_{S^*} = \Ex{\mathbf{Y}} = \sum_{i=1}^n \Pr{\mathbf{Y}_i = 1} = P(L_{S^*})$. Since $\pi_\ell < \eps_0^2/k$ for every $\ell \in S^*$, the union bound yields
\[
    \Pr{\mathbf{Y} \ge 1} \;=\; \Pr{\bigcup_{\ell \in S^*} \{V^*_\ell(\mathbf{R}) \neq \emptyset\}} \;\le\; \sum_{\ell \in S^*} \pi_\ell \;\le\; |S^*| \cdot \frac{\eps_0^2}{k} \;\le\; \eps_0^2.
\]
Conversely, by independence of $\mathbf{Y}_1, \dots, \mathbf{Y}_n$ and the inequality $1 - x \le e^{-x}$,
\[
    \Pr{\mathbf{Y} \ge 1} \;=\; 1 - \prod_{i=1}^n \bigl(1 - \Pr{\mathbf{Y}_i = 1}\bigr) \;\ge\; 1 - \prod_{i=1}^n e^{-\Pr{\mathbf{Y}_i = 1}} \;=\; 1 - e^{-\mu_{S^*}}.
\]
Combining both bounds gives $1 - e^{-\mu_{S^*}} \le \eps_0^2$. Since $1 - e^{-x} \ge x/2$ for $x \in [0, 1]$ (and $1 - e^{-x} > 1/2 > \eps_0^2$ for $x > 1$ when $\eps_0 < 1/2$), we obtain $\mu_{S^*} \le 2\eps_0^2$. Finally, if $D^* = \emptyset$, then $L_{S^*} = L$ and $P(L) = \mu_{S^*} \le 2\eps_0^2 < \eps_0$, contradicting $P(L) > \eps_0$.
\end{proof}

\leminit*
\begin{proof}
For each $\ell \in D^*$, let $U_\ell := \min\{u \in [s_0] : V^*_\ell(\mathbf{R}^{(u)}) \neq \emptyset\}$ (setting $U_\ell := s_0 + 1$ if no such $u$ exists). If $U_\ell \le s_0$, let $c_{0,\ell} \in \Gamma(\mathbf{R}^{(U_\ell)})$ be a representative satisfying~\eqref{eq:property-gonzales}; otherwise choose $c_{0,\ell} \in \mathcal{G}$ arbitrarily (or $0 \in \mathbb{R}^d$ if $\mathcal{G} = \emptyset$, which is excluded on $E_{\mathrm{hit}}$). Let $E_{\mathrm{hit}} := \{\forall \ell \in D^* : U_\ell \le s_0\}$. By \Cref{lem:sample_per_cluster}, $\Pr{E_{\mathrm{hit}}^c} \le 1/4$.

On $E_{\mathrm{hit}}$, we have $C_0 = (c_{0,\ell})_{\ell \in D^*} \in \mathcal{G}^{D^*}$ and $\norm{C_0 - C^*_{D^*}} \le \sum_{\ell \in D^*} \norm{c_{0,\ell} - c^*_\ell} \le 3 \sum_{\ell \in D^*} m(\mathbf{R}^{(U_\ell)}; C^*) \cdot \ind{U_\ell \le s_0}$. For each $\ell \in D^*$ and $u \in [s_0]$, independence of $\mathbf{R}^{(1)}, \dots, \mathbf{R}^{(u)}$ gives
\begin{align*}
    \Ex{m(\mathbf{R}^{(u)}; C^*) \ind{U_\ell = u}}
    &= \prod_{v=1}^{u-1} \Pr{V^*_\ell(\mathbf{R}^{(v)}) = \emptyset} \cdot \Ex{m(\mathbf{R}^{(u)}; C^*) \ind{V^*_\ell(\mathbf{R}^{(u)}) \neq \emptyset}}\\
    &= (1 - \pi_\ell)^{u-1} \, \Exu{\mathbf{R} \sim \mathcal{D}}{m(\mathbf{R}; C^*) \cdot \ind{V^*_\ell(\mathbf{R}) \neq \emptyset}}.
\end{align*}
Summing over $u \in [s_0]$ and using $\sum_{u=1}^{s_0} (1 - \pi_\ell)^{u-1} \le \frac{1}{\pi_\ell} \le \frac{k}{\eps_0^2}$ along with $m(\mathbf{R}; C^*) \ge 0$, we obtain
\[
    \Ex{m(\mathbf{R}^{(U_\ell)}; C^*) \cdot \ind{U_\ell \le s_0}} \;\le\; \frac{\Exu{\mathbf{R} \sim \mathcal{D}}{m(\mathbf{R}; C^*)}}{\pi_\ell} \;\le\; \frac{k \cdot \opt}{\eps_0^2}.
\]
Summing over all $|D^*| \le k$ indices in $D^*$ yields $\Ex{\ind{E_{\mathrm{hit}}} \cdot \norm{C_0 - C^*_{D^*}}} \le \frac{3k^2 \cdot \opt}{\eps_0^2}$. By Markov's inequality (noting that if $\opt = 0$, then $\ind{E_{\mathrm{hit}}}\norm{C_0 - C^*_{D^*}} = 0$ almost surely),
\begin{align*}
    \Pr{\norm{C_0 - C^*_{D^*}} > \frac{12\,k^2 \cdot \opt}{\eps_0^2}}
    &\;\le\; \Pr{E_{\mathrm{hit}}^c} + \Pr{\ind{E_{\mathrm{hit}}} \norm{C_0 - C^*_{D^*}} > \frac{12\,k^2 \cdot \opt}{\eps_0^2}}\\
    &\;\le\; \frac{1}{4} + \frac{1}{4} \;=\; \frac{1}{2}.\qedhere
\end{align*}
\end{proof}

\lemexpectedoutput*
\begin{proof}
On the shared samples $\mathbf{R}^{(1)}, \dots, \mathbf{R}^{(T)}$, define the \emph{oracle trajectory} $(\overline{C}_0, \dots, \overline{C}_T)$ inductively as follows: set $\overline{C}_0 := C_0$, and for each $t \in [T]$, set $m_t := \min\bigl(M,\, |\{i \in [n] : \mathbf{R}^{(t)}_i \neq \bot\}|\bigr)$ and let $q_1, \dots, q_{m_t}$ be the $m_t$ active entries $\mathbf{R}^{(t)}_{i_1}, \dots, \mathbf{R}^{(t)}_{i_{m_t}}$ sorted in non-increasing order of distance to $\overline{C}_{t-1}$ (breaking distance ties by smaller $i \in [n]$, as in Line~13 of \Cref{alg:k-SGD-1+eps}). If $\{m \in [m_t] : q_m \in L_{D^*}\} \neq \emptyset$, let $m^*_t \in [m_t]$ be the smallest index with $q_{m^*_t} \in L_{D^*}$, set $\ell^*_t := \sigma^*(q_{m^*_t}) \in D^*$ and $\xi^*_t := (m^*_t, \ell^*_t)$, and define $\overline{C}_t$ by Lines~15--16; otherwise set $\xi^*_t := \mathrm{skip}$ and $\overline{C}_t := \overline{C}_{t-1}$. Because \Cref{alg:k-SGD-1+eps} enumerates every sequence $(\xi_1, \dots, \xi_T) \in (([M] \times D^*) \cup \{\mathrm{skip}\})^T$ on $\mathbf{R}^{(1)}, \dots, \mathbf{R}^{(T)}$, we deterministically have $\{(D^*, \overline{C}_t) : 0 \le t \le T\} \subseteq \mathcal{C}^*_{\mathrm{traj}}$, so $g_{D^*}(\widetilde{C}') \le \min_{0 \le t \le T-1} g_{D^*}(\overline{C}_t)$.

For each $t \in [T]$, let $A_t$ denote the event that $|\{i \in [n] : \mathbf{R}^{(t)}_i \in L_{S^*}\}| \ge M$. We verify that for every $t \in [T]$ and every outcome $r^{(t)}$ of $\mathbf{R}^{(t)}$,
\begin{equation}\label{eq:iteration_bound}
\begin{split}
    \norm{\overline{C}_t - C^*_{D^*}}^2 \;\le\;& \norm{\overline{C}_{t-1} - C^*_{D^*}}^2 + \eta^2\\
    &\;- 2\eta\bigl(m_{D^*}(r^{(t)}; \overline{C}_{t-1}) - m_{D^*}(r^{(t)}; C^*_{D^*})\bigr) + 4\eta\rho \cdot \ind{A_t},
\end{split}
\end{equation}
by considering three exhaustive cases for $r^{(t)}$:
\begin{enumerate}
\item \emph{No coordinate of $r^{(t)}$ lies in $L_{D^*}$.} Then $\xi^*_t = \mathrm{skip}$, $\overline{C}_t = \overline{C}_{t-1}$, and $m_{D^*}(r^{(t)}; \overline{C}_{t-1}) = m_{D^*}(r^{(t)}; C^*_{D^*}) = 0$. Since $\eta^2 + 4\eta\rho \cdot \ind{A_t} \ge 0$, \eqref{eq:iteration_bound} holds trivially.

\item \emph{At least one of $q_1, \dots, q_{m_t}$ lies in $L_{D^*}$.} By ordering of $q_1, \dots, q_{m_t}$, the first such entry $q_{m^*_t}$ maximizes $\min_{\ell \in D^*} \dist(r^{(t)}_i, \overline{c}_{t-1,\ell})$ over all $i \in [n]$ with $r^{(t)}_i \in L_{D^*}$, whence $\min_{\ell \in D^*} \dist(q_{m^*_t}, \overline{c}_{t-1,\ell})$ equals $m_{D^*}(r^{(t)}; \overline{C}_{t-1})$. Thus the update vector $v_t$ matches \Cref{lem:update_function} (if $\overline{c}_{t-1,\ell^*_t} = q_{m^*_t}$, then $v_t = 0$ and $\overline{C}_t = \overline{C}_{t-1}$ matches Line~18). Since $\norm{C^*_{D^*} - C_0} \le \rho$, we have $C^*_{D^*} \in B(C_0, \rho)$, so orthogonal projection onto the closed convex ball $B(C_0, \rho)$ is non-expansive toward $C^*_{D^*}$~\cite{nesterov2004}:
\begin{align*}
    \norm{\overline{C}_t - C^*_{D^*}}^2
    &\;=\; \norm{\Pi_{B(C_0,\rho)}(\overline{C}_{t-1} - \eta v_t) - C^*_{D^*}}^2
    \;\le\; \norm{\overline{C}_{t-1} - \eta v_t - C^*_{D^*}}^2\\
    &\;=\; \norm{\overline{C}_{t-1} - C^*_{D^*}}^2 + \eta^2 \norm{v_t}^2 - 2\eta \langle v_t, \overline{C}_{t-1} - C^*_{D^*} \rangle\\
    &\;\le\; \norm{\overline{C}_{t-1} - C^*_{D^*}}^2 + \eta^2 - 2\eta\bigl(m_{D^*}(r^{(t)}; \overline{C}_{t-1}) - m_{D^*}(r^{(t)}; C^*_{D^*})\bigr),
\end{align*}
using $\norm{v_t} \le 1$ and \Cref{lem:update_function}. Since $4\eta\rho\cdot\ind{A_t} \ge 0$, \eqref{eq:iteration_bound} holds.

\item \emph{Some coordinate of $r^{(t)}$ lies in $L_{D^*}$, yet none of $q_1, \dots, q_{m_t}$ lies in $L_{D^*}$.} Then $r^{(t)}$ has more than $m_t$ active entries, forcing $m_t = M$ and $q_1, \dots, q_M \in L \setminus L_{D^*} = L_{S^*}$ across $M$ distinct indices $i_1, \dots, i_M \in [n]$; hence $A_t$ holds ($\ind{A_t} = 1$) and $\overline{C}_t = \overline{C}_{t-1}$. Moreover, for any realization $r$ and any $C \in (\mathbb{R}^d)^{D^*}$, if $r_j \in L_{D^*}$ attains $m_{D^*}(r; C)$ with $\ell^* = \sigma^*(r_j) \in D^*$, the triangle inequality gives
\begin{equation}\label{eq:bound-m_r}
    m_{D^*}(r; C) \le \dist(r_j, c_{\ell^*}) \le \dist(r_j, c^*_{\ell^*}) + \norm{c_{\ell^*} - c^*_{\ell^*}} \le m_{D^*}(r; C^*_{D^*}) + \norm{C - C^*_{D^*}}.
\end{equation}
Because both $\overline{C}_{t-1} \in B(C_0, \rho)$ and $C^*_{D^*} \in B(C_0, \rho)$, we have $\norm{\overline{C}_{t-1} - C^*_{D^*}} \le 2\rho$, so $m_{D^*}(r^{(t)}; \overline{C}_{t-1}) - m_{D^*}(r^{(t)}; C^*_{D^*}) \le 2\rho$, establishing~\eqref{eq:iteration_bound}.
\end{enumerate}

Summing~\eqref{eq:iteration_bound} over $t = 1, \dots, T$, telescoping $\norm{\overline{C}_t - C^*_{D^*}}^2$, and using $\norm{\overline{C}_0 - C^*_{D^*}}^2 \le \rho^2$ and $\norm{\overline{C}_T - C^*_{D^*}}^2 \ge 0$ gives
\[
    \sum_{t=1}^T \bigl(m_{D^*}(\mathbf{R}^{(t)}; \overline{C}_{t-1}) - m_{D^*}(\mathbf{R}^{(t)}; C^*_{D^*})\bigr) \;\le\; \frac{\rho^2}{2\eta} + \frac{T\eta}{2} + 2\rho \sum_{t=1}^T \ind{A_t}.
\]
Because $\overline{C}_{t-1}$ depends only on $\mathbf{R}^{(1)}, \dots, \mathbf{R}^{(t-1)}$ and is independent of $\mathbf{R}^{(t)} \sim \mathcal{D}$, conditional expectation yields $\Ex{m_{D^*}(\mathbf{R}^{(t)}; \overline{C}_{t-1}) - m_{D^*}(\mathbf{R}^{(t)}; C^*_{D^*})} = \Ex{g_{D^*}(\overline{C}_{t-1})} - g_{D^*}(C^*_{D^*})$. Dividing by $T$, setting $\eta = \rho/\sqrt{T}$, and using $g_{D^*}(\widetilde{C}') \le \frac{1}{T}\sum_{t=1}^T g_{D^*}(\overline{C}_{t-1})$, we obtain
\[
    \Ex{g_{D^*}(\widetilde{C}')} - g_{D^*}(C^*_{D^*}) \;\le\; \frac{\rho}{\sqrt{T}} + 2\rho \cdot \Pr{A_1}.
\]

Finally, let $\mathbf{Y}_i := \ind{\mathbf{R}^{(1)}_i \in L_{S^*}}$ and $\mathbf{Y} := \sum_{i=1}^n \mathbf{Y}_i$. Whenever $\mathbf{Y} \ge M$, $\binom{\mathbf{Y}}{M} = \sum_{I \subseteq [n], |I|=M} \prod_{i \in I} \mathbf{Y}_i \ge 1$. By Markov's inequality, independence of $(\mathbf{Y}_i)_{i \in [n]}$, and \Cref{lem:bound-L2} ($\sum_{i=1}^n P_i(L_{S^*}) = \mu_{S^*} \le 2\eps_0^2$),
\begin{align*}
    \Pr{A_1} \;=\; \Pr{\mathbf{Y} \ge M} &\;\le\; \Ex{\binom{\mathbf{Y}}{M}} \;=\; \sum_{I \subseteq [n],\, |I|=M} \prod_{i \in I} P_i(L_{S^*})\\
    &\;\le\; \frac{1}{M!}\left(\sum_{i=1}^n P_i(L_{S^*})\right)^M \;\le\; \frac{(2\eps_0^2)^M}{M!}.\qedhere
\end{align*}
\end{proof}

\section{Missing Proofs of \texorpdfstring{\Cref{sec:extension}}{Section 5}}\label{app:extension}

\lemfixedmedian*
\begin{proof}
Discard all zero-probability items from $S$, keeping $S_+ := \{q_{ij} \in S : p_{ij} > 0\}$ with positive real weights $w_q := p_{ij}$. If $S_+$ is empty, returning $k'$ copies of $0 \in \mathbb{R}^d$ achieves cost $0$ deterministically. Likewise, let $U_{\mathrm{unc}} := \{q \in S_+ : K = \emptyset \text{ or } \min_{\ell \in K} \norm{q - c_\ell} > 0\}$; if $U_{\mathrm{unc}}$ contains at most $k'$ distinct points in $\mathbb{R}^d$, returning those distinct points (padded arbitrarily to length $k'$) achieves $\cost_{\mathrm{med}}(\mathcal{D}_S, (C_K, C_{\mathrm{new}})) = 0$ deterministically in $O(|S|kd)$ time.

Assume henceforth that $\opt_{\mathrm{fix}} := \min_{C \in (\mathbb{R}^d)^{k'}} \cost_{\mathrm{med}}(\mathcal{D}_S, (C_K, C)) > 0$, and set $\eps'' := \eps'/4 \in (0, 1/16]$. We proceed in three steps:

\subparagraph*{Step 1: $(12, 32k+1)$-Bicriteria Approximation for Unconstrained $k$-Median on $(S_+, w)$.}
If $S_+$ contains at most $k$ distinct points in $\mathbb{R}^d$, deduplicating $S_+$ by summing weights at identical coordinates gives an exact coreset $(S_{\mathrm{core}}, u)$ of size $m \le k$ deterministically, and we skip directly to Step~3. Otherwise $\opt_k := \min_{A \subset \mathbb{R}^d, |A|=k} \sum_{q \in S_+} w_q \dist(q, A) > 0$, where $\dist(q, A) := \min_{a \in A} \norm{q - a}$. Fix an optimal unconstrained $k$-median center set $A^* = \{a^*_1, \dots, a^*_k\}$ partitioning $S_+ = \bigsqcup_{r=1}^k Q_r$ into Voronoi clusters with weights $W_r := \sum_{q \in Q_r} w_q$ and costs $\opt_r := \sum_{q \in Q_r} w_q \norm{q - a^*_r}$ ($\sum_{r=1}^k \opt_r = \opt_k$).

Consider one trial of sequential $D^1$-sampling of length $\beta := 32k$: pick an arbitrary $b_0 \in S_+$, set $B_0 := \{b_0\}$, and for $t = 1, \dots, \beta$, if $\Phi(B_{t-1}) := \sum_{q \in S_+} w_q \dist(q, B_{t-1}) > 0$, sample $b_t \in S_+$ with probability $w_q \dist(q, B_{t-1}) / \Phi(B_{t-1})$ and set $B_t := B_{t-1} \cup \{b_t\}$ (else $B_t := B_{t-1}$). At step $t$, call cluster $r \in [k]$ \emph{heavy} if $\Phi_{B_{t-1}}(Q_r) := \sum_{q \in Q_r} w_q \dist(q, B_{t-1}) > 6\,\opt_r$, and \emph{light} otherwise; since $B_{t-1} \subseteq B_s$ for all $s \ge t-1$, any light cluster remains light thereafter. Whenever $\Phi(B_{t-1}) > 12\,\opt_k$, light clusters contribute at most $6\sum_{r=1}^k \opt_r = 6\,\opt_k < \frac{1}{2}\Phi(B_{t-1})$, so heavy clusters carry more than $\frac{1}{2}\Phi(B_{t-1})$ of the $D^1$-mass. Moreover, for any heavy $r$, let $D_r := \dist(a^*_r, B_{t-1})$; since $\Phi_{B_{t-1}}(Q_r) \le W_r D_r + \opt_r$, we have $W_r D_r > 5\,\opt_r$. By Markov's inequality, $Q_r^{\mathrm{core}} := \{q \in Q_r : W_r \norm{q - a^*_r} \le 2\,\opt_r\}$ has weight at least $\frac{1}{2}W_r$, and every $q \in Q_r^{\mathrm{core}}$ satisfies $\dist(q, B_{t-1}) \ge D_r - \frac{2\opt_r}{W_r} > \frac{3}{5}D_r$, so
\[
    \sum_{q \in Q_r^{\mathrm{core}}} w_q \dist(q, B_{t-1}) \;\ge\; \frac{1}{2}W_r \cdot \frac{3}{5}D_r \;=\; \frac{3}{10}W_r D_r \;>\; \frac{1}{4}\bigl(W_r D_r + \opt_r\bigr) \;\ge\; \frac{1}{4}\Phi_{B_{t-1}}(Q_r),
\]
and sampling $b_t \in Q_r^{\mathrm{core}}$ yields $\Phi_{B_t}(Q_r) \le \sum_{q \in Q_r} w_q (\norm{q - a^*_r} + \norm{b_t - a^*_r}) \le 3\,\opt_r$, permanently converting $r$ from heavy to light. Thus, conditioned on $B_{t-1}$, the indicator $Z_t$ that either $\Phi(B_{t-1}) \le 12\,\opt_k$ or step $t$ converts a heavy cluster to light satisfies $\Pr{Z_t = 1 \mid B_{t-1}} \ge \frac{1}{2}\cdot\frac{1}{4} = \frac{1}{8}$. Because at most $k - 1$ conversions can occur without exhausting all $k$ clusters, $\Phi(B_\beta) > 12\,\opt_k$ implies $\sum_{t=1}^\beta Z_t < k$. Comparing against $X \sim \mathrm{Binomial}(32k, 1/8)$ ($\Ex{X} = 4k$) via the multiplicative Chernoff bound gives
\[
    \Pr{\Phi(B_\beta) > 12\,\opt_k} \;\le\; \Pr{X \le k} \;\le\; e^{-(3/4)^2 \cdot 4k / 2} \;=\; e^{-9k/8} \;<\; \frac{1}{3}.
\]
Repeating $4$ independent trials in $O(|S|kd)$ total time and keeping $B$ ($|B| \le 32k+1$) minimizing $\Phi(B)$ guarantees $\Phi(B) \le 12\,\opt_k$ with probability at least $1 - (1/3)^4 = 80/81 > 15/16$.

\subparagraph*{Step 2: Strong Unconstrained $k$-Median Coreset.}
Conditioned on $\Phi(B) \le 12\,\opt_k$, running sensitivity-based group sampling~\cite{FeldmanL11,CohenAddadSS21} initialized with the $(12, 32k+1)$-bicriteria solution $B$ on $(S_+, w)$ takes $\tilde{O}(|S|kd + \poly(k/\eps')d)$ time (independent of weight aspect ratio) and outputs, with conditional probability at least $15/16$, a positively-weighted strong $(1 \pm \eps'')$-coreset $(S_{\mathrm{core}}, u)$ of size $m := |S_{\mathrm{core}}| = \tilde{O}(k/\eps''^4) = \tilde{O}(k/\eps'^4)$ for unconstrained $k$-median on $(S_+, w)$. Setting $\cost_{\mathrm{core}}(\widetilde{C}) := \sum_{x \in S_{\mathrm{core}}} u_x \min_{c \in \widetilde{C}} \norm{x - c}$, a union bound shows that with overall probability at least $1 - \frac{1}{16} - \frac{1}{16} = \frac{7}{8}$, every $k$-tuple $\widetilde{C} \in (\mathbb{R}^d)^k$ satisfies
\begin{equation}\label{eq:strong-coreset}
    (1 - \eps'')\,\cost_{\mathrm{med}}(\mathcal{D}_S, \widetilde{C})
    \;\le\; \cost_{\mathrm{core}}(\widetilde{C})
    \;\le\; (1 + \eps'')\,\cost_{\mathrm{med}}(\mathcal{D}_S, \widetilde{C}).
\end{equation}
In particular, since $(C_K, C) \in (\mathbb{R}^d)^k$ has $|K| + k' = k$ centers for every $C \in (\mathbb{R}^d)^{k'}$, \eqref{eq:strong-coreset} preserves the fixed-center objective $C \mapsto \cost_{\mathrm{med}}(\mathcal{D}_S, (C_K, C))$ within $(1 \pm \eps'')$ uniformly over $(\mathbb{R}^d)^{k'}$.

\subparagraph*{Step 3: Deterministic Partition Enumeration and Convex $1$-Median Optimization.}
We enumerate all $(k'+1)$-partitions $(P_0, P_1, \dots, P_{k'})$ of $S_{\mathrm{core}}$ (requiring $P_0 = \emptyset$ when $K = \emptyset$; at most $(k'+1)^m \le (k+1)^m = 2^{\tilde{O}(k/\eps'^4)}$ partitions). For a fixed partition, points in $P_0$ are served by $C_K$, and for each $r \in [k']$ with $P_r \neq \emptyset$, we deterministically $(1 + \eps'')$-approximate the convex weighted $1$-median objective $\psi_r(c) := \sum_{x \in P_r} u_x \norm{x - c}$ (with $U_r := \sum_{x \in P_r} u_x > 0$ and $\psi_r^* := \min_{c \in \mathbb{R}^d} \psi_r(c)$ attained at $c^*_r$) as follows:
\begin{enumerate}
\item Evaluate $\psi_r(x)$ for all $x \in P_r$ in $O(m^2 d)$ time and pick $x_0 \in \argmin_{x \in P_r} \psi_r(x)$. Choosing $x_{\min} \in \argmin_{x \in P_r} \norm{x - c^*_r}$ gives $U_r \norm{x_{\min} - c^*_r} \le \psi_r^*$, so $\psi_r(x_0) \le \psi_r(x_{\min}) \le \psi_r^* + U_r \norm{x_{\min} - c^*_r} \le 2\psi_r^*$, and $U_r \norm{x_0 - c^*_r} \le \psi_r(x_0) + \psi_r^* \le 3\psi_r(x_0)$, i.e., $\norm{x_0 - c^*_r} \le R_0 := 3\psi_r(x_0)/U_r$. If $\psi_r(x_0) = 0$, set $\hat{c}_r := x_0$.
\item Otherwise $\psi_r(x_0) > 0$. Set $T_1 := \lceil 36/\eps''^2 \rceil$, $\eta_1 := \frac{R_0}{U_r \sqrt{T_1}}$, and $z_0 := x_0$, and iterate $z_t := z_{t-1} - \eta_1 g_r(z_{t-1})$ for $t = 1, \dots, T_1$, where $g_r(z) := \sum_{x \in P_r : x \neq z} u_x \frac{z - x}{\norm{z - x}} \in \partial \psi_r(z)$ satisfies $\norm{g_r(z)} \le U_r$. Set $\hat{c}_r \in \argmin_{0 \le t < T_1} \psi_r(z_t)$ (for $P_r = \emptyset$, set $\hat{c}_r := 0 \in \mathbb{R}^d$). By convex subgradient descent~\cite[Theorem~3.2.2]{nesterov2004},
\[
    \psi_r(\hat{c}_r) - \psi_r^* \;\le\; \frac{\norm{z_0 - c^*_r}^2}{2\eta_1 T_1} + \frac{\eta_1 U_r^2}{2} \;\le\; \frac{R_0 U_r}{\sqrt{T_1}} \;=\; \frac{3\psi_r(x_0)}{\sqrt{T_1}} \;\le\; \frac{6\psi_r^*}{6/\eps''} \;=\; \eps'' \psi_r^*.
\]
\end{enumerate}
Returning $C_{\mathrm{new}} = (\hat{c}_1, \dots, \hat{c}_{k'})$ minimizing $\cost_{\mathrm{core}}((C_K, C_{\mathrm{new}}))$ across all enumerated partitions guarantees $\cost_{\mathrm{core}}((C_K, C_{\mathrm{new}})) \le (1 + \eps'')\min_{C \in (\mathbb{R}^d)^{k'}} \cost_{\mathrm{core}}((C_K, C))$ (attained on the partition induced by an optimal tuple for $\cost_{\mathrm{core}}$) in $(k+1)^m \cdot k \cdot O(m^2 d + md/\eps''^2) = 2^{\tilde{O}(k/\eps'^4)} \cdot d$ time. Combining with~\eqref{eq:strong-coreset} on the $7/8$-probability event gives
\[
    \cost_{\mathrm{med}}\bigl(\mathcal{D}_S, (C_K, C_{\mathrm{new}})\bigr)
    \;\le\; \frac{(1 + \eps'')^2}{1 - \eps''}\,\opt_{\mathrm{fix}}
    \;\le\; (1 + \eps')\,\opt_{\mathrm{fix}},
\]
since $(1 + x/4)^2 / (1 - x/4) \le 1 + x$ for all $x \in (0, 1/4]$.
\end{proof}

\lemsgdcal*
\begin{proof}
By \Cref{lem:initialization-1+eps}, with probability at least $1/2$ some $C_0 \in \mathcal{G}^{D^*}$ satisfies $\norm{C_0 - C^*_{D^*}} \le \frac{12k^2}{\eps_0^2}\opt$. Taking expectations over $\mathbf{R} \sim \mathcal{D}$ in~\eqref{eq:bound-m_r} yields $g_{D^*}(C_0) \le g_{D^*}(C^*_{D^*}) + \frac{12k^2}{\eps_0^2}\opt$. Conditioned on this $C_0$, \Cref{lem:finding partition} (with $\alpha = 0$, $\beta = \frac{12k^2}{\eps_0^2}$, and $\eps_0 \le 1/18$) guarantees that with probability at least $7/8$, the tuple $C'_0 = \textsc{CompleteSparse}(\mathcal{D}, k, \eps_0, C_0)$ in Line~5 satisfies
\[
    \opt \;\le\; \Phi_0 \;=\; g_{\mathcal{D}}(C'_0) \;\le\; (1 + 12\eps_0)\left(1 + \frac{12k^2}{\eps_0^2}\right)\opt \;\le\; \frac{5}{3} \cdot \frac{13k^2}{\eps_0^2}\,\opt \;<\; \frac{24k^2}{\eps_0^2}\,\opt.
\]
Let $E_{\mathrm{cal}}$ be the joint event that both bounds hold, so $\Pr{E_{\mathrm{cal}}} \ge \frac{1}{2} \cdot \frac{7}{8} = \frac{7}{16}$.

Condition on $E_{\mathrm{cal}}$. If $\opt = 0$, then $\norm{C_0 - C^*_{D^*}} = 0$, so $(D^*, C_0) \in \mathcal{C}'$ (added in Line~4) already satisfies $g_{D^*}(C_0) = 0 \le g_{D^*}(C^*_{D^*}) + \eps_0\opt$. If $\opt > 0$, then $\Phi_0 \in [\opt,\, \frac{24k^2}{\eps_0^2}\opt)$, so some integer $\tau^* \in \{0, 1, \dots, \lceil \log_2(24k^2/\eps_0^2) \rceil\}$ satisfies $\opt \le \Phi_0 / 2^{\tau^*} < 2\opt$. The corresponding radius guess $\rho_{\tau^*} = \frac{12k^2}{\eps_0^2}(\Phi_0 / 2^{\tau^*})$ in Line~8 satisfies
\[
    \norm{C_0 - C^*_{D^*}} \;\le\; \frac{12k^2}{\eps_0^2}\,\opt \;\le\; \rho_{\tau^*} \;<\; \frac{24k^2}{\eps_0^2}\,\opt.
\]
Applying \Cref{lem:expected_output-1+eps} to $(D^*, C_0, \rho_{\tau^*})$ (whose SGD samples $\mathbf{R}^{(1)}, \dots, \mathbf{R}^{(T)}$ in Line~9 are independent of $E_{\mathrm{cal}}$) with $T = \lceil \frac{2304 k^4}{\eps_0^6} \rceil \ge \bigl(\frac{48k^2}{\eps_0^3}\bigr)^2$ and $M = \lceil \frac{\ln(96k^2/\eps_0^3)}{\ln(1/(2\eps_0^2))} \rceil$ (so $(2\eps_0^2)^M \le \frac{\eps_0^3}{96k^2}$) yields a pair $(D^*, \widetilde{C}') \in \mathcal{C}'$ satisfying
\begin{align*}
    \Ex{g_{D^*}(\widetilde{C}') \;\middle|\; E_{\mathrm{cal}}} - g_{D^*}(C^*_{D^*})
    &\;\le\; \frac{\rho_{\tau^*}}{\sqrt{T}} + 2\rho_{\tau^*} \cdot \frac{(2\eps_0^2)^M}{M!}\\
    &\;<\; \left(\frac{24k^2}{\eps_0^2 \sqrt{T}} + \frac{48k^2 (2\eps_0^2)^M}{\eps_0^2}\right)\opt\\
    &\;\le\; \left(\frac{\eps_0}{2} + \frac{\eps_0}{2}\right)\opt \;=\; \eps_0\,\opt.\qedhere
\end{align*}
\end{proof}

\lemruntime*
\begin{proof}
Recall $\eps_0 = \min(\eps, 1)/18 = \Theta(\eps)$ for $\eps \in (0, 1)$. If $P(L) \le \eps_0$, Lines~3--6 invoke \Cref{lem:fixed-median} ($S = L$, $K = \emptyset$, $\eps' = \eps_0/4$) $\lceil \log_2(2/\delta)\rceil = O(\log(2/\delta))$ times and evaluate $\cost_{\mathrm{med}}(\mathcal{D}, C^{(u)})$ in $O(nzkd)$ time per run, taking
\[
    O\bigl(\log(2/\delta)\bigr) \cdot \Bigl(\tilde{O}(nzkd) + 2^{\tilde{O}(k/\eps^4)} \cdot d\Bigr) \;=\; 2^{\tilde{O}(k/\eps^4)} \cdot \tilde{O}\bigl(nzd\log(2/\delta)\bigr)
\]
time, which is bounded by $2^{\tilde{O}(k^4/\eps^6)} \cdot \tilde{O}(nzd\log(2/\delta))$ since $k/\eps^4 \le k^4/\eps^6$ for all $k \ge 1$ and $\eps \in (0, 1)$.

Now suppose $P(L) > \eps_0$. First consider a single call to $\textsc{CompleteSparse}$ (\Cref{alg:complete-sparse}): computing distances from $L$ to $C_K$ takes $O(nzkd)$ time, sorting $L$ takes $O(nz\log(nz))$ time, and \Cref{lem:fixed-median} runs in $\tilde{O}(nzkd) + 2^{\tilde{O}(k/\eps^4)} \cdot d$ time, totaling $\tilde{O}(nzkd) + 2^{\tilde{O}(k/\eps^4)} \cdot d$.

Next consider a single call to $\textsc{DenseClustersSGD}$ (\Cref{alg:k-SGD-1+eps}):
\begin{itemize}
\item Drawing $s_0 = \tilde{O}(k/\eps^2)$ samples takes $O(s_0 nz)$ time, and running Gonzalez's algorithm on each takes $O(s_0 nkd) = \tilde{O}(nk^2 d / \eps^2)$ time, yielding $|\mathcal{G}| \le s_0 k = \tilde{O}(k^2/\eps^2)$.
\item There are $2^k - 1$ non-empty subsets $K \subseteq [k]$ and $|\mathcal{G}|^{|K|} \le (s_0 k)^k = 2^{O(k\log(k/\eps))}$ initial tuples $C_0$. For each $(K, C_0)$, running $\textsc{CompleteSparse}$ and \Cref{lem:cost-computation} takes $\tilde{O}(nzkd) + 2^{\tilde{O}(k/\eps^4)} \cdot d$ time.
\item There are $O(\log(k/\eps))$ scale guesses $\tau$. For each $\tau$, drawing $T = \Theta(k^4/\eps^6)$ samples takes $O(T nz)$ time. Notice $M = O\bigl(1 + \frac{\log k}{\log(1/\eps)}\bigr) = \tilde{O}(1)$, so the number of choice sequences is
\[
    (M|K| + 1)^T \;=\; \bigl(\tilde{O}(k)\bigr)^{O(k^4/\eps^6)} \;=\; 2^{\tilde{O}(k^4/\eps^6)}.
\]
In each step $t \in [T]$ along a choice sequence, finding the up to $M$ farthest active entries of $r^{(t)}$ from $C_{t-1}^{\mathrm{cur}}$ via linear-time selection takes $O(nkd + M\log M) = \tilde{O}(nkd)$ time, and updating and projecting takes $O(kd)$ time.
\end{itemize}
Hence one call to $\textsc{DenseClustersSGD}$ runs in $2^{\tilde{O}(k^4/\eps^6)} \cdot \tilde{O}(nzd)$ time (absorbing $k$ and $2^{\tilde{O}(k/\eps^4)}$ into $2^{\tilde{O}(k^4/\eps^6)}$) and outputs a set $\mathcal{C}'$ of size $|\mathcal{C}'| = 2^{\tilde{O}(k^4/\eps^6)}$.

Finally, \Cref{alg:pk-center1+eps} repeats this $H = O\bigl(\frac{1}{\eps}\log\frac{2}{\delta}\bigr)$ times, runs $\textsc{CompleteSparse}$ on each $(K, C_K) \in \mathcal{C}'$, and evaluates $g_{\mathcal{D}}(C)$ via \Cref{lem:cost-computation} for each $C \in \mathcal{C}$, yielding a total running time of
\[
    O\!\left(\frac{1}{\eps}\log\frac{2}{\delta}\right) \cdot 2^{\tilde{O}(k^4/\eps^6)} \cdot \Bigl(\tilde{O}(nzkd) + 2^{\tilde{O}(k/\eps^4)} \cdot d\Bigr)
    \;=\; 2^{\tilde{O}(k^4/\eps^6)} \cdot \tilde{O}\bigl(nzd \cdot \log(2/\delta)\bigr).\qedhere
\]
\end{proof}

\section*{AI Statement}
All the results presented in this paper were obtained by the authors. All algorithms, theoretical ideas, and technical contributions proposed in this work were developed by the authors. The initial version of the paper, including all theoretical results and proofs, was written by the authors. Subsequently, Gemini 4 Carbon was used to assist with language polishing, improving the clarity and readability of the manuscript, and suggesting revisions to improve its overall presentation. The use of this AI tool was limited to editorial and writing assistance; it did not contribute to the development of the research ideas, algorithms, or proofs. All final content was reviewed and approved by the authors, who take full responsibility for the paper.

\end{document}